# Spectroscopy of *TESS*-selected hot variable stars

H. L. Worters,[1]★ D. Kilkenny,[2] P. Németh,[3] A. S. Baran[4] and R. H. Østensen[5]

[1] *South African Astronomical Observatory, P.O. Box 9, Observatory, 7935 Cape Town, South Africa*
[2] *Department of Physics & Astronomy, University of the Western Cape, Private Bag X17, Bellville 7535, South Africa*
[3] *Astroserver.org, Fő tér 1, 8533 Malomsok, Hungary*
[4] *ARDASTELLA Research Collaboration, Department of Physics, Astronomy, and Materials Science, Missouri State University, Springfield, MO 65897, USA*
[5] *Recogito AS, Storgaten 72, N-8200 Fauske, Norway*

## ABSTRACT

We report spectral types for over 300 stars selected as candidate hot subdwarf stars and shown to be variable by data from the *Transiting Exoplanet Survey Satellite* (*TESS*). Atmospheric parameters determined from low-dispersion spectrograms are provided for many of the targets. In our sample, we find 164 sdB stars, 77 sdB binaries, 21 cataclysmic variables, and small numbers of main sequence, white dwarf, sdO, sdOB, and intermediate helium-rich subdwarf stars. Several stars appear rather peculiar and are discussed in more detail; TIC 360220395, for example, appears to be an old planetary nebula nucleus.

## 1 INTRODUCTION

Hot subdwarf stars are subluminous stars of equivalent spectral types to O and B stars. They have evolved beyond the red-giant stage following the onset of core helium-burning and – in the HR diagram – lie at the blue end of the horizontal branch. As the end of helium-burning approaches, they evolve to somewhat higher luminosity and temperature before cooling to the white dwarf stages. An extensive review of their properties, atmospheres and evolution has been given by U. Heber (2016). Studies of the extended horizontal-branch stage of stellar evolution – the hot subdwarf stars – have been significantly enhanced over the last few decades by the steady discovery of variability, extrinsic and intrinsic, within the broad group.

The first eclipsing subdwarf systems were found decades ago – the sdOB system, AA Dor (D. Kilkenny, R. W. Hilditch & J. E. Penfold 1978), and the sdB system, HW Vir (J. W. Menzies & F. Marang 1986). These, and other short-period systems (typically $\sim$ 0.1 d to a few days), have led to accurate determinations of stellar and orbital parameters, including cases where extremely careful measurement has detected the faint companion, permitting absolute determination of the masses of both components (e.g. D. Hoyer et al. 2015; M. Vučković et al. 2016).

An unexpected result from continued observation of eclipsing systems was the discovery of orbital period variations; first for HW Vir (D. Kilkenny, M. Harrop-Allin & F. Marang 1991) and then for a number of other systems. An early suggestion that orbital period change might be due to a third body in the system (D. Kilkenny, F. Marang & J. W. Menzies 1994) was followed by a number of attempts to fit period changes in several binaries by modelling one or more additional components – usually exoplanets – but generally these failed the test of time. Currently, it would appear that while additional bodies cannot be ruled out, it is hard to explain the variations only by these (see e.g. fig. 8 of A. S. Baran et al. 2018) and it seems that there must be some other process involved, such as the Applegate mechanism (M. C. P. Bours et al. 2016; A. Yates et al. 2026).

The first pulsating hot subdwarfs to be discovered were found in the Edinburgh-Cape (EC) blue object survey (R. S. Stobie et al. 1997) at about the same time that their existence was predicted theoretically (S. Charpinet et al. 1996). These were the rapidly pulsating sdB stars ($\mathrm{sdBV}_r$; D. Kilkenny et al. 1997) which have very short periods (typically $\sim$2–8 min) and are pressure (*p*-) mode pulsators. A few years later, the somewhat cooler slowly pulsating sdB stars ($\mathrm{sdBV}_s$) were discovered by E. M. Green et al. (2003) and are multiperiodic gravity (*g*-) mode pulsators with periods of the order of an hour. Some stars have been found to exhibit both *p*- and *g*-mode variations (R. Oreiro et al. 2004; A. Baran et al. 2005; S. Schuh et al. 2006) and are usually referred to as hybrid pulsators. While most sdBV stars pulsate in low-amplitude, non-radial modes, some have been found to have higher amplitude, radial modes (see e.g. B. N. Barlow et al. 2010; C. W. Bradshaw et al. 2026). In 2005, the first He-sdB pulsator, LS IV $-14^\circ 116$, was discovered (A. Ahmad & C. S. Jeffery 2005) with periods in the 30–90 min range. Finally, the first sdO pulsator (sdOV) was discovered (P. A. Woudt et al. 2006) with nine periods between 1 and 2 min. sdO pulsators have also been found in $\omega$ Cen at rather lower temperatures ($\sim$50 000 K) than the field equivalents (S. K. Randall et al. 2011, 2016) and may represent a separate class of sdO variables, perhaps related to the very rapidly pulsating EC 03089-6421 (D. Kilkenny, H. L. Worters & R. H. Østensen 2017).

★ E-mail: hannah@saao.ac.za

Pulsating hot subdwarf stars provide the opportunity to model the structure of stars via identification of pulsation modes (see e.g. V. Van Grootel et al. 2008; S. Charpinet et al. 2008), and – potentially – to determine the rate of evolution via secular frequency changes caused by radius/mean density changes. Recently, the existence of pulsating subdwarf stars in much longer-period, non-eclipsing binaries (periods of a few hundreds of days) has been used by T. Otani et al. (2018, 2022) to determine orbital parameters using the ‘observed minus calculated’ (O-C) method.

The observational study of the extended horizontal branch can be said to have started with the publication of a list of ‘faint blue’ stars by M. L. Humason & F. Zwicky (1947) – the ‘HZ’ stars. This was a search for new white dwarf stars; at that time it was not known that field ‘hot subdwarf’ stars existed and it was speculated that these objects might be very distant luminous stars. The HZ list was followed by surveys throughout the second half of the 20th century (e.g. B. Iriarte & E. Chavira 1957; E. Chavira 1958; G. Haro & W. J. Luyten 1962; W. J. Luyten 1969) ending with the northern Palomar-Green (PG) survey (R. F. Green, M. Schmidt & J. Liebert 1986) and the southern EC survey (R. S. Stobie et al. 1997). These surveys were typically carried out using wide-field Schmidt cameras and photographic emulsions. Detailed study was one star at a time and the whole process was – by modern standards – slow and painstaking. Still, many important discoveries were made, as sketched above.

By the late 20th century, it was clear that dedicated ground-based surveys using repeated, high-cadence observations of selected areas – first for dark matter detection, using gravitational microlensing effects, later for exoplanet searches – were, as a by-product, generating vast amounts of variable star data. Amongst these, the Optical Gravitational Lensing Survey (OGLE; A. Udalski et al. 1997) stands out in terms of the hot subdwarf stars. Already more than a hundred new reflection-effect or eclipsing subdwarf binaries have been detected by OGLE, increasing the number of known systems manyfold and forming the basis of the EREBOS project to determine stellar and orbital parameters for a large sample of short-period systems (V. Schaffenroth et al. 2019, 2021).

Most recently, satellite missions – again, primarily intended for the discovery of exoplanets – have provided vast amounts of data. The *Kepler* mission (W. J. Borucki et al. 2010) covered some 115 square degrees, repeatedly measured over half a million stars and substantially contributed to the study of all types of variable stars. The superlative data quality, the $\sim$3 yr almost uninterrupted baseline and the relatively high cadences of observation have provided many new insights. As examples in the hot subdwarf field, new discoveries include the clear demonstration of stochasticity in the pulsations of an sdB star (R. H. Østensen et al. 2014); the discovery of orbital Doppler beaming in sdB+WD binaries (S. Bloemen et al. 2011; J. H. Telting et al. 2012) and radial differential rotation in a hybrid pulsator (H. M. Foster et al. 2015). Many new *g*-mode sdB pulsators were also discovered.

A successor space mission to *Kepler* – the *Transiting Exoplanet Survey Satellite* (*TESS*; G. R. Ricker et al. 2014) – is also searching for Earth-like planets around nearby stars. Unlike *Kepler*, it has covered essentially the whole sky (at a cadence of 30 min, with selected stars being recorded at a 2 min cadence) with a minimum continuous coverage of a month and progressively longer for areas nearer the ecliptic poles. This has now been repeated, including a cadence of 20 s, again for a (relatively) small number of selected objects.[1] The work presented here is a spectroscopic follow-up of *TESS* objects in the Southern Ecliptic Hemisphere detected as variable and suspected of being hot subdwarf stars but having no published spectral classification.

## 2 SELECTION OF TARGETS

Our target list was compiled from stars found to be variable in *TESS* data by S. K. Sahoo et al. (2020) and having no published spectral type. Targets for that paper were suspected hot subdwarf stars taken from the S. Geier (2020) catalogue, which used *Gaia* selection cuts of $G_{BP} - G_{RP} < 0.7$ and $G < 19$ mag. (The colour indices do not always unambiguously select the required objects). Each target showing a *TESS* signal that could be interpreted as pulsation was marked as a potential hot subdwarf pulsator. Since *TESS* pixels are squares of 21 arcsec size, each candidate was first checked for contamination to identify the correct source of the variational signal (S. K. Sahoo et al. 2023). Contaminating stars that showed variability were also added to our list for spectral typing, as were several objects initially designated as ‘hot subdwarf candidates’ but later found to be more likely other types of variable stars. Thus, our list is not homogeneous or complete. We then collected spectroscopic data for these objects, as described below, to derive their spectral types and determine atmospheric parameters. Our survey was limited to objects in the Southern Ecliptic Hemisphere and mostly in the southern sky. Results of the variability analysis can be found in S. K. Sahoo et al. (2020, 2023) and A. S. Baran et al. (2021).

During the course of the spectroscopic observations, a small number of additional targets deemed to be potentially interesting (e.g. new ‘hot subdwarf candidates’) were added to the project; these usually do not have *TESS* data, but the classifications may still be of value.

## 3 SPECTROSCOPIC OBSERVATIONS

The spectroscopic observations reported here were all obtained with the 1.9-m telescope at the Sutherland site of the South African Astronomical Observatory (SAAO), using the Cassegrain spectrograph, SpUpNIC (L. A. Crause et al. 2019). Grating 7 (300 lines $mm^{-1}$) was used to achieve a wavelength range of 3500–9000 Å at $R \sim 500$. This low-resolution grating was selected in order to maximize the wavelength range to aid the primary objective of spectral classification.

All target spectra were sandwiched between CuAr arc lamp exposures at a maximum interval of 20 min. To improve signal-to-noise ratio, in most cases, two or more consecutive 20-min integrations were co-added (without any velocity correction). Eleven weeks of observations were made, distributed over a two-year period, to cover targets at all right ascensions.

Bias subtraction, flatfield correction and wavelength calibration were carried out using the PYTHON-based Titus-Saures-Rex Spectroscopic Routines (N. Titus 2021) developed specifically for SpUpNIC data.

[1] See https://science.nasa.gov/mission/tess/ for details.

# 4 RESULTS

## 4.1 Spectral classification

Spectral types were assigned to the target stars using essentially the same processes as in the EC survey (R. S. Stobie et al. 1997). In brief, because our spectrograms extend to about 3500 Å in the blue, we used the Balmer series lines to estimate roughly the stellar surface gravity as follows: in high-gravity white dwarf stars, Balmer lines are only visible to about $n = 8$ or 9; in hot subdwarf stars to $n = 10$–12; and in main-sequence B stars to about $n = 14$ or more (with allowance for the signal-to-noise ratio of each spectrogram).

For the hot subdwarf stars, we then followed the classification scheme of S. Moehler et al. (1990): stars with weak or no He I absorption are sdB; stars with He I and weak He II (usually only 4686 Å is visible) are sdOB; and stars with He II but no He I are sdO. For the He-rich subdwarfs, the He-sdB stars have strong He I and weak He II but no hydrogen; the He-sdO stars have strong He II and maybe weak He I. (Pickering series He II lines with even $n$ values appear at similar wavelengths to the Balmer series, so it is usually difficult to tell by eye if hydrogen is present, especially at low dispersion). Hot subdwarfs which exhibit a Ca II K line are classed sdB+F; those with Ca II K line and *G* band are classed sdB+G. (Ca II can also be interstellar, but most of our targets are relatively nearby and often at higher Galactic latitudes, so that interstellar features would tend to be weak and sharp-if visible at all. The presence of the *G* band means the Ca II line is almost certainly stellar. Because our spectrograms extend much further redwards than those of the EC survey, the Na D lines are also a useful indicator of binarity.

The small number of white dwarf stars in our sample were classified by comparison with the Spectral Atlas of F. Wesemael et al. (1993) which contains a rather nice set of white dwarf spectra in the optical region. Stars exhibiting significant (or strong) emission – Balmer series; often He II 4686 Å and the blended feature near 4650 Å; and sometimes He I – are classified without differentiation as cataclysmic variables (CVs).

The spectral types so determined are listed in column 5 of Table 1. These types are classical in that they are derived from visual inspection of blue spectra. We would not detect such things as white dwarfs or very cool companions, for example. In some cases, however, we have found published results with a classification such as sdB+WD and sdB+dM (from radial velocity studies). Where we have included such types in Table 1, an appropriate reference is given in the ‘comments’ column of the table to indicate that these are not our spectral-type classifications. Similarly, where we have found other classifications of known variable stars, a reference to the discovery paper is listed in the Comments column. We have also cross-checked our targets against papers by P. Németh et al. (2012), A. Kawka et al. (2015), and D. L. Holdsworth et al. (2017), which carried out atmospheric analyses for significant numbers of evolved stars, and indicate with the comments N12, K15 or H17 where overlap (but not spectral-type difference) exists.

### 4.1.1 *Some discrepant stars*

Comparison of our assigned spectral types with $T_{\rm eff}$ and $\log g$ values, determined as described in Section 4.2, revealed discrepancies for 29 stars – mostly that the spectral types appeared to be sdB but the spectral analysis indicated $\log g$ in the range 4–5, perhaps too high for main-sequence stars but too low for hot subdwarfs (U. Heber 2016). Re-examination of the spectrograms gave no clear reason to change any of our assigned spectral types, and so *Gaia* parallaxes were used to calculate stellar distances. The interstellar reddening for each star was then estimated using the Stilism maps (R. Lallement et al. 2014; L. Capitanio et al. 2017), and then absolute magnitudes could be determined. In a number of cases, only minimum values of reddening could be obtained (usually because the Galactic latitude was high and reddening values only extended to a few hundred parsecs) so that only a faint limit could be found for $M_G$. In those cases, it was clear that (as expected for high-latitude objects) the reddening value was low and tending to a limit with increasing distance, so that the derived $M_G$ limit values should not be greatly in error. These are included in the ‘comments’ column of Table 1.

Excluding white dwarf stars, of the 29 stars we checked, only four fall into the approximate range $3 < M_G < 6$, where local hot subdwarf stars are found (H. Dawson et al. 2024). Only five stars have absolute magnitudes brighter than $-3$, and for all of these the parallax values are not well-determined. (An extreme case, TIC 280098635, has $\pi = 0.02 \pm 0.02$ mas, so is effectively indeterminate. If we allow $4\sigma$ error and set $\pi = 0.1$ mas, then the distance is 10 kpc and $M_G \sim -9.6$). Still, these objects could be main-sequence B stars (spectra notwithstanding). It is possible that spectra of rapidly rotating B stars could appear similar to those of sdB stars, as rotation would broaden the Balmer series and tend to smear weak He I lines. The remainder of the objects appear too bright to be hot subdwarf stars and several magnitudes too faint to be main sequence; possibly they are blue horizontal-branch stars. We considered that they might be blue, low-amplitude pulsators which can occur in this region of the HR diagram (P. Pietrukowicz et al. 2017), but the anomalous stars do not have the right range of pulsation periods (see Table 2).

### 4.1.2 *The sdB+stars*

We classified 77 stars as sdB+F or sdB+G binaries, as described in Section 4.1, using the Balmer series confluence and the presence of the Ca II K line and *G* band (e.g. 11 are qualified – sdB(+F?) – where the late-type features are weak and might not be real). However, there were some disagreements between our classifications and a few published results as well as between ourselves, so we went over the process again (more than once). Some of the classifications were easy – the existence of He I lines plus a strong K line or *G* band is fairly clear evidence of binarity. For objects with no He I, we used some other indicators. For example, there are small groups of metal line blends (e.g. around 4500–4600 and 5000–5100 Å) which are unresolved at the low dispersion we used but start to become apparent around late A and strengthen through the F and G stars. The Ca II K line is quite weak at A0 but by F0 is comparable to H $\epsilon$ (+H line) and H8. So, a spectrum showing these strong metallic blends but a weak K line is likely to be binary. Mg II 4481, which is strong in early A stars and fades towards later types, is another useful comparator. But generally, the Balmer series look too broad and shallow to be main-sequence stars, although velocity effects (stellar rotation, pulsation, and orbital motion) can significantly broaden spectral features and metal-weak stars can confuse the issue.

We are reasonably confident in most of these classifications, but aware that contradictions still exist. We have indicated other

**Table 1.** Full target list with spectral types and atmospheric parameters obtained from the spectroscopic analysis.

| TIC/Name | RA (hh:mm:ss) | Dec. (dd:mm:ss) | G (mag) | SpT | $T_{\rm eff}$ (K) | $\log g$ (cm $s^{-2}$) | $\log(n_{\rm He}/n_{\rm H})$ | Parallax (mas) | Distance (kpc) | Comments/References |
|---|---|---|---|---|---|---|---|---|---|---|
| 138707823 | 00:03:22 | −23:38:58 | 13.25 | sdB | 28250±310 | 5.56±0.06 | −2.57±0.10 | 1.54±0.04 | 0.65±0.02 | sdB+WD, R. Culpan et al. (2022), K15 |
| 201251043 | 00:03:33 | −54:43:01 | 11.93 | sdB | 30980±210 | 5.83±0.06 | −2.47±0.10 | 2.58±0.04 | 0.39±0.01 | |
| 12379252 | 00:05:09 | −26:31:48 | 15.99 | sdB(+F?) | 32330±480 | 5.91±0.09 | −2.47±0.22 | 0.48±0.06 | 2.08±0.26 | He I; weak K line? |
| 322009509 | 00:12:43 | −45:51:15 | 15.26 | sdOB | 36000±340 | 6.30±0.07 | −1.82±0.05 | 0.43±0.05 | 2.31±0.28 | IR excess, H17 (JL166) |
| 80290366 | 00:31:41 | −47:25:20 | 12.36 | sdB | 31230±440 | 5.90±0.08 | −2.63±0.16 | 2.13±0.04 | 0.47±0.01 | H17 (JL194) |
| 80427831 | 00:42:48 | −44:13:25 | 13.64 | sdB | 31370±250 | 6.40±0.13 | −3.19±0.30 | 1.55±0.03 | 0.64±0.01 | sdB+WD, L. Morales-Rueda et al. (2005) |
| 66493797 | 01:01:17 | −33:42:45 | 12.58 | sdB | 33040±200 | 6.42±0.07 | −3.28±0.34 | 2.09±0.05 | 0.48±0.01 | K15 |
| 67584818 | 01:08:26 | −32:43:11 | 12.21 | sdB | 26630±350 | 5.46±0.06 | −2.56±0.18 | 2.63±0.06 | 0.38±0.01 | |
| 11489563 | 01:12:11 | −26:13:27 | 13.1 | sdB | 30430±180 | 5.84±0.06 | −2.85±0.23 | 1.78±0.04 | 0.56±0.01 | |
| 199732600 | 01:29:11 | −43:10:27 | 14.57 | sdB | 29910±490 | 5.46±0.12 | −2.58±0.11 | 0.79±0.03 | 1.27±0.05 | |
| 92984690 | 01:52:50 | −16:35:30 | 13.48 | sdB | 33820±490 | 5.77±0.09 | −2.37±0.10 | 2.44±0.05 | 0.41±0.01 | |
| 62381958 | 01:56:31 | −13:54:26 | 12.25 | sdOB | 36790±320 | 5.62±0.06 | −1.22±0.05 | 2.87±0.11 | 0.35±0.01 | sdBV, D. Kilkenny et al. (2009), H17 |
| 231062312 | 02:05:56 | −59:38:35 | 13.05 | sdB | 21910±470 | 5.05±0.07 | −3.02±0.17 | 0.30±0.02 | 3.37±0.23 | $M_G \sim 0$. bhb? |
| 332742020 | 02:11:38 | −01:13:45 | 14.0 | sdB | 25610±300 | 5.49±0.05 | −2.73±0.08 | 0.95±0.04 | 1.05±0.04 | |
| 220021405 | 02:13:12 | −50:04:40 | 14.26 | sdB | 33860±240 | 6.08±0.06 | −2.68±0.10 | 1.62±0.03 | 0.62±0.01 | |
| 146251617 | 02:20:59 | −34:23:35 | 13.35 | sdB | 27010±280 | 5.49±0.07 | −3.25±0.18 | 1.73±0.03 | 0.58±0.01 | sdBV, C. Koen et al. (2010); H17 |
| 279342801 | 02:22:19 | −23:24:56 | 11.99 | sdB | 31120±300 | 5.91±0.07 | −2.99±0.11 | 3.16±0.05 | 0.32±0.01 | K15 |
| 49593787 | 02:28:36 | −36:25:45 | 13.43 | sdB | 31430±400 | 5.42±0.06 | | 1.22±0.03 | 0.82±0.02 | sdB+K0V, J. Vos et al. (2019) |
| 337216760 | 02:32:36 | 06:38:52 | 11.91 | sdB | 19750±370 | 4.81±0.11 | −0.69±0.08 | 1.45±0.04 | 0.69±0.02 | sdB3VHe15, J. S. Drilling et al. (2013) |
| 142200764 | 02:32:54 | −43:10:27 | 13.72 | sdB | 32050±470 | 5.72±0.06 | −2.80±0.15 | 1.18±0.06 | 0.85±0.04 | sdBV, D. Kilkenny, C. Koen & H. Worters (2010); K15 |
| 64111698 | 02:41:03 | −19:00:11 | 12.53 | sdB | 22560±310 | 4.96±0.13 | −3.81±0.36 | 1.47±0.04 | 0.68±0.02 | $M_G < 3$; sdB, D. Kilkenny & S. Muller (1989) |
| 280098635 | 03:08:34 | −73:27:17 | 15.7 | sdB | 34480±210 | 4.78±0.26 | −1.07±0.08 | 0.02±0.02 | | sdB, D. O’Donoghue et al. (2013) |
| 220573709 | 03:09:50 | −64:10:32 | 14.67 | sdO | 45720±1710 | 5.77±0.19 | −1.70±0.17 | 1.22±0.03 | 0.82±0.02 | sdOV, D. Kilkenny et al. (2017) |
| 423763742 | 03:26:14 | −25:18:37 | 14.58 | sdB | 31610±350 | 5.56±0.07 | $<-4.00$ | 0.83±0.04 | 1.20±0.06 | |
| 394678374 | 03:28:32 | −82:57:15 | 14.41 | sdB | 25380±480 | 6.02±0.09 | −3.95±0.27 | 1.46±0.02 | 0.68±0.01 | |
| 457168745 | 03:45:34 | 02:47:51 | 10.93 | sdB | 27490±350 | 5.72±0.04 | −2.66±0.17 | 5.86±0.05 | 0.17±0.01 | sdB3VIIHe4, J. S. Drilling et al. (2013) |
| 279433960 | 03:52:46 | −17:10:50 | 14.57 | sdB | 28710±370 | 5.97±0.06 | −2.85±0.12 | 0.89±0.04 | 1.12±0.05 | |

**Table 1** – *continued*

| TIC/Name | RA (hh:mm:ss) | Dec. (dd:mm:ss) | G (mag) | SpT | $T_{\rm eff}$ (K) | $\log g$ (cm $s^{-2}$) | $\log(n_{\rm He}/n_{\rm H})$ | Parallax (mas) | Distance (kpc) | Comments/References |
|---|---|---|---|---|---|---|---|---|---|---|
| 471013461 | 03:54:46 | −40:15:32 | 14.7 | sdB | 30430±230 | 5.62±0.05 | $<-2.64$ | 0.69±0.03 | 1.46±0.06 | |
| 471013514 | 03:54:46 | −40:15:32 | 14.24 | sdB | 30730±260 | 5.89±0.11 | $<-2.69$ | 0.67±0.03 | 1.46±0.06 | |
| 332697630 | 04:13:19 | −13:41:02 | 12.48 | He-sdO | 44960±920 | 5.11±0.10 | 1.61±0.01 | 1.41±0.04 | 0.71±0.02 | |
| 33834484 | 04:15:21 | −72:51:41 | 14.0 | sdB | 25330±460 | 5.46±0.06 | −2.63±0.09 | 1.14±0.02 | 0.88±0.02 | |
| 70963660 | 04:20:04 | −17:27:08 | 14.35 | sdB | 25350±560 | 5.34±0.13 | −2.78±0.19 | 1.10±0.03 | 0.91±0.03 | |
| 152373379 | 04:22:04 | −25:31:00 | 13.63 | sdB | 23480±320 | 5.12±0.05 | −2.58±0.14 | 1.12±0.03 | 0.89±0.02 | |
| 139682931 | 04:25:07 | −23:37:52 | 14.96 | sdB(+F?) | 18950±220 | 4.98±0.05 | −1.97±0.17 | 0.12±0.03 | 8.4±2.0 | He I; K line. sdB, D. Kilkenny et al. (2015) |
| 293165262 | 04:26:29 | −59:06:09 | 14.3 | sdB | 24270±330 | 5.31±0.05 | −2.67±0.12 | 0.95±0.03 | 1.05±0.03 | |
| 178893906 | 04:30:27 | −27:52:21 | 13.47 | sdB | 31130±390 | 5.63±0.06 | −3.01±0.16 | 1.46±0.03 | 0.68±0.02 | |
| 56124677 | 04:42:46 | −07:16:54 | 14.57 | sdB | 16620±500 | 4.76±0.10 | −2.68±0.27 | 0.91±0.03 | 1.10±0.04 | $M_G < 4.2$ |
| 77372867 | 04:51:21 | −37:43:06 | 16.08 | sdB | 31530±1060 | 4.38±0.12 | −1.04±0.12 | 0.14±0.04 | 7.3±2.0 | $M_G < 1.6$; sdB, D. Kilkenny et al. (2015) |
| 9358354 | 04:52:13 | −09:16:34 | 14.12 | sdB | 27020±530 | 5.56±0.09 | −2.57±0.10 | 1.02±0.03 | 0.98±0.03 | |
| 369394241 | 04:53:52 | −36:49:14 | 13.79 | sdB | 30460±1030 | 5.62±0.17 | −2.66±0.32 | 1.21±0.03 | 0.83±0.02 | |
| 146323153 | 04:55:47 | −20:34:16 | 12.14 | sdB+F | 25560±100 | 6.21±0.20 | −3.21±0.28 | 1.25±0.03 | 0.80±0.02 | |
| 220459208 | 04:59:18 | −53:52:54 | 12.28 | He-sdB | 34950±2160 | 5.52±0.10 | 1.82±0.01 | 2.47±0.04 | 0.40±0.01 | |
| 457225725 | 05:03:27 | 02:07:23 | 14.29 | sdB | 25040±280 | 5.71±0.07 | −3.33±0.07 | 1.34±0.04 | 0.75±0.02 | |
| 685209944 | 05:04:49 | −53:05:53 | 17.0 | sdB | 14640±380 | 3.61±0.07 | −1.89±0.38 | | | |
| 200323355 | 05:05:47 | −45:34:45 | 16.43 | sdB+? | 38610±1110 | 6.22±0.17 | −1.44±0.11 | 0.46±0.04 | 2.18±0.19 | See note in Section 6 |
| 397064286 | 05:07:35 | 03:48:15 | 14.17 | sdB | 27310±430 | 5.77±0.07 | −3.34±0.19 | 1.22±0.03 | 0.82±0.02 | K15, N12 |
| 672703009 | 05:15:42 | 07:28:45 | 16.06 | DOA? | 73350±8450 | 7.57±0.29 | | 2.76±0.07 | 0.36±0.01 | See note in Section 5.1 |
| 309658435 | 05:16:10 | −60:57:37 | 14.93 | sdB | 26810±450 | 5.64±0.07 | −2.71±0.15 | 0.74±0.03 | 1.35±0.05 | See note in Section 6 |
| 189012795 | 05:16:20 | −16:33:35 | 15.3 | CV | | | | 1.25±0.03 | 0.80±0.02 | |
| 139397815 | 05:19:47 | −19:16:53 | 13.59 | sdB | 30170±280 | 5.60±0.15 | −2.72±0.20 | 1.10±0.03 | 0.91±0.03 | Ecl. bin. J. K. Ratzloff et al. (2020) |
| 309791758 | 05:20:44 | −61:29:50 | 14.53 | sdB | 27700±470 | 5.34±0.08 | −3.11±0.19 | 0.83±0.03 | 1.20±0.05 | |
| 247871256 | 05:51:31 | 12:24:37 | 12.1 | sdB+F | | | | 1.29±0.07 | 0.77±0.04 | sdA? A1 IV, L.-y. Zhang et al. (2023) |
| 139481265 | 05:52:59 | 11:18:46 | 13.32 | sdB | 32700±280 | 5.73±0.05 | −2.25±0.10 | 2.28±0.03 | 0.44±0.01 | |
| 141684783 | 06:00:49 | −72:51:37 | 14.53 | sdB | 24470±510 | 5.26±0.12 | −2.67±0.12 | 0.89±0.02 | 1.13±0.03 | |
| 95332541 | 06:02:44 | −13:51:03 | 15.32 | CV? | 80460±1380 | 7.73±0.18 | | 2.59±0.04 | 0.39±0.01 | GW Vir var. M. Uzundag et al. (2021) |
| 153279970 | 06:11:36 | 09:46:17 | 14.07 | sdB | 29220±340 | 5.34±0.13 | −2.75±0.20 | 1.24±0.03 | 0.81±0.02 | |
| 33743252 | 06:12:47 | −17:40:30 | 13.99 | sdB | 30470±220 | 5.61±0.07 | −2.77±0.17 | 1.23±0.03 | 0.81±0.02 | |
| 37737816 | 06:14:14 | −25:04:36 | 16.86 | CV | | | | 0.62±0.05 | 1.62±0.13 | |
| 166983785 | 06:15:09 | 08:13:18 | 12.45 | sdB+F | | | | 0.76±0.03 | 1.32±0.05 | ∼B9/A0? $M_G \sim 1.5$ |
| 60523137 | 06:26:12 | −21:07:30 | 16.21 | sdB | 13470±250 | 5.54±0.04 | $<-4.63$ | 0.27±0.04 | 3.76±0.57 | Ecl. bin. S. K. Sahoo et al. (2020) |
| 438226559 | 06:26:24 | 15:21:55 | 11.74 | sdB+F | | | | 0.98±0.02 | 1.02±0.02 | A?/sdA? A1 V, L.-y. Zhang et al. (2023) |
| 42566802 | 06:26:29 | −02:50:46 | 16.01 | sdB | 30750±390 | 5.86±0.09 | | 0.57±0.05 | 1.75±0.16 | |
| 36995993 | 06:31:53 | −00:19:13 | 14.9 | sdB | 23110±780 | 5.35±0.09 | −2.68±0.22 | 1.02±0.03 | 0.98±0.03 | sdB+WD V. Schaffenroth et al. (2023) |
| 333432673 | 06:41:15 | −13:41:24 | 15.21 | CV | 105930±1350 | 9.36±0.55 | | 2.57±0.04 | 0.39±0.01 | GW Vir var. M. Uzundag et al. (2021) |
| 202273662 | 06:47:53 | 06:55:04 | 12.47 | sdB | 16260±280 | 4.91±0.05 | −2.99±0.32 | 0.60±0.30 | 1.67±0.85 | $M_G \sim 0.3$ |

**Table 1** – *continued*

| TIC/Name | RA (hh:mm:ss) | Dec. (dd:mm:ss) | G (mag) | SpT | $T_{\rm eff}$ (K) | $\log g$ ($cm\ s^{-2}$) | $\log(n_{\rm He}/n_{\rm H})$ | Parallax (mas) | Distance (kpc) | Comments/References |
|---|---|---|---|---|---|---|---|---|---|---|
| 155018370 | 06:49:40 | 15:12:28 | 14.57 | sdB+G | | | | 0.36±0.14 | 2.8±1.1 | |
| 155018386 | 06:49:41 | 15:11:58 | 12.79 | sdB+G | | | | 0.93±0.02 | 1.08±0.02 | |
| 53746254 | 06:54:05 | −24:41:41 | 14.09 | sdB | 27140±400 | 5.25±0.11 | −3.11±0.24 | 1.10±0.03 | 0.91±0.02 | |
| 53826859 | 06:54:48 | −25:22:08 | 14.24 | sdB | 29070±460 | 5.21±0.05 | −1.33±0.04 | 0.57±0.03 | 1.76±0.10 | |
| 282810113 | 06:54:52 | −02:23:40 | 13.18 | sdB | 28810±240 | 5.61±0.08 | −3.33±0.48 | 1.63±0.03 | 0.61±0.01 | |
| 62973790 | 06:57:28 | −24:51:38 | 11.47 | sdB+G | | | | 0.83±0.02 | 1.20±0.03 | |
| 63428034 | 07:01:06 | −25:23:17 | 12.48 | sdB+G | | | | 0.09±0.20 | | F1? |
| 63884928 | 07:03:22 | −25:54:17 | 11.83 | A0 | | | | 0.70±0.13 | 1.43±0.26 | |
| 81151597 | 07:05:14 | −23:34:30 | 12.93 | sdB+G | | | | 0.66±0.02 | 1.51±0.05 | |
| 148583977 | 07:06:16 | −17:04:13 | 14.46 | sdB | 26510±650 | 4.84±0.09 | −1.61±0.06 | 0.20±0.02 | 5.03±0.51 | |
| 168429146 | 07:07:50 | −02:21:41 | 10.91 | sdB+F | 7540±100 | 4.87±0.08 | | 2.44±0.20 | 0.41±0.03 | $\delta$ Sct? A7, V. V. Nesterov et al. (1995) |
| 168595004 | 07:07:56 | −01:08:08 | 10.82 | sdB+G | | | | 1.23±0.04 | 0.81±0.03 | $\delta$ Sct? A5, V. V. Nesterov et al. (1995) |
| 262753655 | 07:12:00 | 11:32:23 | 10.52 | sdB+F | | | | 1.69±0.02 | 0.59±0.01 | K line, *G* band; He I? |
| 262759774 | 07:12:02 | 06:54:37 | 15.02 | DAe | 50070±2700 | 6.85±0.25 | −4.74±0.68 | 0.63±0.03 | 1.59±0.08 | CV? See note in Section 5.2 |
| 99681245 | 07:13:49 | −23:30:02 | 11.58 | sdB+G | | | | 0.99±0.03 | 1.01±0.03 | F0? |
| 284029149 | 07:13:57 | 05:57:56 | 14.25 | pec. | | | | 2.14±0.42 | 0.47±0.09 | CV? See note in Section 5.2 |
| 284130265 | 07:14:37 | 01:09:34 | 11.68 | sdB+F | | | | 0.94±0.02 | 1.07±0.02 | |
| 284329074 | 07:14:42 | 01:09:53 | 15.27 | DAe | 59310±3080 | 6.22±0.33 | −4.12±0.88 | 0.87±0.05 | 1.15±0.06 | CV? See note in Section 5.2 |
| 98487756 | 07:15:21 | −32:14:22 | 14.21 | sdB | 26200±430 | 4.82±0.05 | −4.18±0.32 | 0.13±0.02 | 7.9±1.3 | $M_G \sim 1$; bhb? |
| 98487738 | 07:15:23 | −32:14:49 | 11.22 | F1 | | | | 0.87±0.02 | 1.14±0.02 | $\delta$ Sct star |
| 231483009 | 07:16:44 | −30:11:23 | 15.35 | sdB | 23690±690 | 5.23±0.09 | −1.73±0.18 | 0.58±0.03 | 1.72±0.09 | |
| 100472259 | 07:17:32 | −22:33:52 | 11.69 | sdB+F | | | | 0.76±0.39 | 1.32±0.68 | |
| 440828323 | 07:17:59 | 15:08:42 | 12.73 | sdB+G | | | | 0.73±0.02 | 1.37±0.03 | F3? |
| 453168096 | 07:20:20 | 07:20:26 | 14.88 | sdB+G | | | | 5.72±0.69 | 0.17±0.02 | See note in Section 5.3 |
| 10011123 | 07:20:58 | −04:58:55 | 12.53 | sdB | 26600±600 | 5.14±0.07 | −2.83±0.19 | 1.87±0.05 | 0.53±0.01 | |
| 749940934 | 07:21:04 | −12:45:25 | 12.46 | sdB+F | | | | 1.08±0.04 | 0.93±0.04 | |
| 318043125 | 07:23:04 | 02:04:37 | 15.13 | CV | | | | 0.74±0.03 | 1.36±0.06 | |
| 187657618 | 07:23:18 | −08:50:19 | 10.03 | sdB | 17480±250 | 4.91±0.06 | | 0.99±0.06 | 1.01±0.06 | Ecl. bin. S. K. Sahoo et al. (2020) |
| 385924208 | 07:25:06 | −13:56:14 | 11.61 | B9? | | | | 0.26±0.26 | | sdB+F? |
| 139334900 | 07:26:06 | −21:05:05 | 13.02 | sdB+F? | | | | 0.66±0.10 | 1.51±0.23 | He I; weak K line? |

**Table 1** – *continued*

| TIC/Name | RA (hh:mm:ss) | Dec. (dd:mm:ss) | G (mag) | SpT | $T_{\rm eff}$ (K) | $\log g$ ($\rm cm\ s^{-2}$) | $\log (n_{\rm He}/n_{\rm H})$ | Parallax (mas) | Distance (kpc) | Comments/References |
|---|---|---|---|---|---|---|---|---|---|---|
| 64670889 | 07:27:29 | −01:18:01 | 10.5 | sdB+F | | | | 1.85±0.02 | 0.54±0.01 | |
| 50106987 | 07:27:58 | −13:32:33 | 12.8 | sdB/∼B5? | 19550±400 | 3.57±0.06 | | 0.25±0.02 | 3.95±0.27 | $M_G \sim -1.4$ |
| 113929655 | 07:35:06 | −34:12:04 | 10.52 | sdB | 13750±320 | 4.60±0.06 | −2.58±0.48 | 1.03±0.15 | 0.97±0.14 | $M_G \sim 0.3$ |
| 415273200 | 07:39:21 | −20:38:31 | 13.93 | sdB | 14730±310 | 4.98±0.07 | | 2.73±0.31 | 0.37±0.04 | $M_G \sim 6$ |
| 783552438 | 07:39:21 | −18:26:21 | 12.79 | sdB+F | 7880±80 | 5.15±0.32 | | 1.16±0.15 | 0.86±0.11 | |
| 415273187 | 07:39:24 | −20:38:14 | 10.12 | sdB+G | | | | 2.79±0.07 | 0.36±0.01 | |
| 257068255 | 07:42:36 | 02:01:18 | 15.06 | CV | | | | 0.68±0.03 | 1.48±0.06 | |
| 126209897 | 07:43:01 | −28:00:36 | 11.37 | sdB+F | | | | 1.03±0.03 | 0.97±0.03 | ∼A3? |
| 140674813 | 07:44:58 | −20:42:38 | 10.25 | sdB+F | | | | 2.44±0.33 | 0.41±0.05 | Weak K line; He I? |
| 140753138 | 07:45:50 | −22:23:31 | 12.86 | sdB+F | | | | 1.36±0.08 | 0.73±0.04 | Weak K line; He I? |
| 32302937 | 07:49:33 | −09:05:44 | 14.25 | sdB | 30410±610 | 5.52±0.21 | −2.18±0.15 | 0.88±0.03 | 1.14±0.04 | |
| 468912698 | 07:52:57 | 05:59:09 | 14.78 | sdB | 26850±530 | 5.77±0.07 | −2.72±0.28 | 0.83±0.04 | 1.21±0.06 | |
| 54275411 | 07:52:58 | −16:06:19 | 12.06 | sdB(+F?) | 18020±240 | 4.86±0.06 | −2.32±0.11 | | | He I; weak K line? |
| 142841028 | 07:56:45 | −23:25:08 | 11.62 | bhb | | | | 1.50±0.10 | 0.67±0.04 | |
| 455095580 | 08:12:43 | 06:00:30 | 15.12 | sdB | 33860±440 | 6.23±0.07 | −2.47±0.07 | 0.86±0.05 | 1.17±0.07 | |
| 147520378 | 08:21:14 | −30:16:56 | 12.22 | sdB+F | | | | 0.96±0.02 | 1.04±0.02 | |
| 19690565 | 08:21:16 | −08:28:23 | 15.07 | sdB | 34630±480 | 6.07±0.12 | −3.30±0.41 | 0.77±0.04 | 1.30±0.07 | |
| 366353515 | 08:23:40 | 08:19:36 | 14.68 | sdB/DA? | 31730±230 | 6.24±0.15 | −2.32±0.10 | 0.81±0.05 | 1.24±0.07 | sdB+WD, T. Kupfer et al. (2017) |
| 800381314 | 08:25:17 | 11:31:06 | 14.63 | sdB+G | 35560±640 | 5.64±0.11 | $<-3$ | 0.74±0.03 | 1.36±0.05 | K line, *G* band, |
| 118083764 | 08:32:43 | −58:43:12 | 11.11 | sdB+F? | | | | 1.89±0.03 | 0.53±0.01 | A? $\delta$ Sct? |
| 323174439 | 08:35:35 | −81:00:58 | 13.3 | sdB | 26690±410 | 5.50±0.05 | −2.97±0.21 | 1.78±0.02 | 0.56±0.01 | |
| 196417751 | 08:37:27 | −26:07:11 | 11.87 | sdB | 19010±200 | 4.92±0.09 | −2.36±0.18 | 0.67±0.05 | 1.50±0.11 | $M_G \sim 0.6$, bhb? |
| 366656123 | 08:41:22 | 06:30:29 | 14.81 | sdB | 31200±370 | 5.43±0.10 | −2.67±0.19 | 0.78±0.04 | 1.27±0.07 | |
| 181142865 | 08:41:58 | −40:33:49 | 11.11 | sdB+F | | | | 1.91±0.05 | 0.52±0.01 | |
| 834530823 | 08:42:16 | −17:13:57 | 16.47 | sdB | 27200±670 | 5.25±0.10 | −2.63±0.17 | 0.40±0.07 | 2.48±0.40 | |
| 1103460 | 08:42:19 | −17:12:59 | 11.75 | sdB+F | | | | 0.88±0.02 | 1.14±0.03 | |
| 190720627 | 08:55:24 | −37:06:46 | 11.07 | sdB+F | | | | 1.41±0.12 | 0.71±0.06 | |
| 95752908 | 09:02:04 | −07:20:47 | 12.02 | sdOB | 32780±190 | 5.40±0.04 | −1.61±0.06 | 3.34±0.06 | 0.30±0.01 | sdBV, H17 |
| 95785714 | 09:02:57 | −07:59:19 | 15.86 | CV | | | | 1.30±0.05 | 0.77±0.03 | |
| 126486580 | 09:06:18 | −48:37:42 | 9.3 | sdB+F | 11860±130 | 4.38±0.06 | −2.95±0.33 | 2.02±0.06 | 0.49±0.01 | ∼B9/A0? |
| 3120302 | 09:14:39 | −38:33:42 | 16.51 | CV | | | | 0.71±0.05 | 1.40±0.09 | |
| 309437982 | 09:14:47 | −82:01:15 | 11.62 | sdB | 31490±590 | 4.50±0.07 | −1.30±0.24 | 0.08±0.03 | 12.2±4.7 | ∼B1? See note in Section 5.4 |

**Table 1** – *continued*

| TIC/Name | RA (hh:mm:ss) | Dec. (dd:mm:ss) | G (mag) | SpT | $T_{\rm eff}$ (K) | $\log g$ ($\rm cm\ s^{-2}$) | $\log (n_{\rm He}/n_{\rm H})$ | Parallax (mas) | Distance (kpc) | Comments/References |
|---|---|---|---|---|---|---|---|---|---|---|
| 359056669 | 09:19:16 | −63:07:29 | 13.43 | CV | | | | 1.50±0.01 | 0.67±0.01 | |
| 296724066 | 09:27:05 | −14:40:45 | 14.34 | sdB | 18410±770 | 4.80±0.22 | <−1.2 | 0.18±0.03 | 5.61±0.88 | $M_G \sim 0$, bhb? |
| 362098036 | 09:41:14 | −62:53:56 | 11.48 | sdB? | 21190±370 | 3.24±0.04 | −0.97±0.08 | 0.20±0.02 | 5.11±0.52 | ∼B2? See note in Section 5.4 |
| 25836205 | 09:43:04 | −31:57:22 | 13.14 | sdB | 31160±320 | 5.86±0.05 | −2.39±0.17 | 1.81±0.03 | 0.55±0.01 | HW Vir light curve (*TESS*) |
| 442128473 | 09:44:14 | −59:06:46 | 10.84 | sdB+F | | | | 14.59±1.15 | 0.07±0.01 | |
| 442750342 | 09:45:36 | −55:15:54 | 12.82 | sdB | 23820±360 | 5.14±0.05 | −2.77±0.07 | 2.11±0.04 | 0.47±0.01 | |
| 363534697 | 09:50:32 | −63:35:49 | 16.29 | sdB+F | 21250±1010 | 5.38±0.17 | | 0.24±0.04 | 4.14±0.65 | |
| 269540771 | 09:53:31 | −64:16:29 | 13.48 | sdB+F | | | | 0.32±0.01 | 3.06±0.11 | |
| 469248153 | 09:54:23 | −58:22:09 | 12.18 | sdB+F | | | | 0.84±0.03 | 1.19±0.04 | |
| 854453711 | 09:54:23 | −58:22:27 | 15.6 | sdB(+F?) | 29170±370 | 5.49±0.06 | −0.88±0.05 | 0.46±0.03 | 2.19±0.13 | Strong He I; weak K line? |
| 33318760 | 10:00:41 | −11:51:34 | 15.2 | sdOB | 34770±420 | 5.81±0.05 | −2.09±0.22 | 0.72±0.05 | 1.39±0.09 | sdBV, D. Kilkenny et al. (2006), H17 |
| 29723252 | 10:04:31 | −35:03:41 | 14.03 | sdB | 27120±630 | 5.23±0.08 | −2.24±0.23 | 1.13±0.03 | 0.89±0.02 | |
| 70717873 | 10:06:41 | −35:39:39 | 13.64 | sdB? | 21700±430 | 4.88±0.08 | <−3.7 | 0.20±0.02 | 5.01±0.46 | $M_G \sim 0$, bhb? |
| 102207188 | 10:16:57 | −47:39:22 | 12.22 | ∼B1 | 29850±1120 | 4.83±0.12 | −1.23±0.07 | 0.11±0.02 | 9.1±1.7 | $M_G < -4$ |
| 102291871 | 10:17:40 | −46:50:09 | 14.77 | sdB | 21430±400 | 5.47±0.09 | −3.05±0.27 | 1.33±0.021 | 0.75±0.01 | |
| 71340025 | 10:18:49 | −33:31:49 | 13.77 | sdB | 28230±420 | 5.82±0.08 | −3.16±0.27 | 1.21±0.03 | 0.83±0.02 | |
| 71338192 | 10:19:08 | −30:57:28 | 11.0 | sdB(+F?) | | | | 4.00±0.08 | 0.25±0.01 | He I; weak K line? |
| 458334907 | 10:39:16 | −53:57:03 | 11.57 | sdB+F | | | | 0.57±0.02 | 1.75±0.06 | |
| 146721954 | 10:39:59 | −47:01:26 | 16.29 | CV | | | | 0.75±0.04 | 1.34±0.07 | |
| 391825813 | 10:40:52 | −13:17:34 | 15.65 | sdB | 35480±540 | 5.72±0.05 | −1.66±0.07 | 0.69±0.06 | 1.45±0.12 | |
| 449492139 | 10:42:12 | −73:13:16 | 12.48 | sdB+F | | | | 0.14±0.03 | 7.3±1.4 | See note in Section 5.5 |
| 188086093 | 10:46:22 | −27:46:53 | 14.89 | sdB | 28060±430 | 5.50±0.06 | −3.39±0.36 | 0.87±0.04 | 1.15±0.05 | |
| 147136095 | 10:47:13 | −42:29:01 | 15.1 | sdB | 15930±520 | 4.27±0.08 | −2.95±0.70 | 0.34±0.03 | 2.97±0.23 | $M_G \sim 2.3$ |
| 147136087 | 10:47:18 | −42:29:30 | 10.77 | sdB+G | | | | 1.39±0.02 | 0.72±0.01 | $\delta$ Sct? |
| 178621334 | 11:02:30 | −47:36:08 | 13.33 | sdB | 27550±340 | 5.53±0.05 | −3.19±0.54 | 1.49±0.03 | 0.67±0.01 | |
| 80851607 | 11:05:31 | −53:00:43 | 12.63 | sdB+F | | | | 0.56±0.01 | 1.80±0.04 | |
| 933707513 | 11:05:32 | −53:01:00 | 16.87 | sdB | 30500±390 | 6.01±0.07 | −3.24±0.31 | 0.46±0.06 | 2.18±0.27 | |
| 151641733 | 11:07:43 | −37:31:58 | 12.63 | sdB+F | 22720±4340 | 5.17±0.05 | | 1.02±0.02 | 0.98±0.02 | |
| 396874449 | 11:13:48 | −08:00:20 | 13.65 | sdB | 22640±280 | 5.69±0.04 | −2.85±0.15 | 1.68±0.04 | 0.59±0.02 | |
| 20448010 | 11:14:22 | −24:21:29 | 12.76 | sdB | 21280±200 | 5.44±0.08 | −2.25±0.11 | 1.98±0.04 | 0.51±0.01 | K15, N12 |
| 82591181 | 11:18:32 | −49:38:16 | 13.07 | ∼ B5 | | | | 0.17±0.02 | 6.08±0.77 | |
| 281555312 | 11:22:47 | −62:05:20 | 16.06 | CV | | | | 0.83±0.04 | 1.21±0.05 | |
| 280246753 | 11:23:31 | −60:31:31 | 12.24 | sdB(+F?) | | | | 0.78±0.12 | 1.29±0.20 | Weak K line? |
| 452718256 | 11:30:02 | −25:20:48 | 13.98 | sdOB | 30950±310 | 5.33±0.04 | −1.78±0.07 | 1.36±0.04 | 0.74±0.02 | Weak He II. sdBV, D. Kilkenny, H. L. Worters & A. E. Lynas-Gray (2019) |
| 163144312 | 11:30:11 | −46:14:01 | 11.38 | sdB | 27290±450 | 4.60±0.05 | | 0.34±0.03 | 2.95±0.26 | $M_G < -1.5$ |
| 356730219 | 11:36:58 | −78:08:38 | 12.01 | sdB+F | | | | 0.10±0.02 | 9.6±2.1 | |
| 14680532 | 11:37:29 | −28:09:42 | 12.62 | sdB | 23510±290 | 5.16±0.05 | −2.42±0.09 | 1.72±0.05 | 0.58±0.02 | |
| 265631178 | 11:37:50 | −57:22:34 | 14.44 | CV | | | | 1.66±0.02 | 0.60±0.01 | |
| 219512715 | 11:38:46 | −21:05:55 | 14.13 | sdB | 34130±340 | 5.88±0.05 | <−3.7 | 0.76±0.08 | 1.31±0.14 | IR excess |

**Table 1** – *continued*

| TIC/Name | RA | Dec. | G | SpT | $T_{\rm eff}$ | $\log g$ | $\log(n_{\rm He}/n_{\rm H})$ | Parallax | Distance | Comments/References |
| --- | --- | --- | --- | --- | --- | --- | --- | --- | --- | --- |
| | (hh:mm:ss) | (dd:mm:ss) | (mag) | | (K) | ($cm\ s^{-2}$) | | (mas) | (kpc) | |
| 219641382 | 11:40:51 | −22:54:46 | 13.15 | sdB+G | 25990±220 | 5.40±0.04 | $< -2.9$ | 1.36±0.03 | 0.74±0.02 | |
| 321175529 | 11:41:00 | −61:34:13 | 12.18 | sdB | 17270±130 | 5.74±0.10 | $< -1.8$ | 0.94±0.17 | 1.06±0.20 | See note in Section 6 |
| 32660909 | 11:45:25 | −28:12:27 | 14.45 | sdB+G | | | | 0.59±0.02 | 1.71±0.06 | sdB+A, D. Kilkenny et al. (1997) |
| 94246301 | 11:48:09 | −48:51:01 | 11.93 | B1 | 31000±530 | 4.47±0.07 | −1.14±0.16 | 0.08±0.04 | 13.1±6.7 | |
| 386644511 | 11:48:11 | −13:46:18 | 14.26 | sdB | 30120±460 | 5.53±0.10 | −2.61±0.16 | 1.02±0.04 | 0.98±0.04 | |
| 61762775 | 11:49:01 | −47:32:39 | 12.67 | ∼B4 | | | | 0.16±0.03 | 6.4±1.0 | |
| 61876577 | 11:50:37 | −44:34:26 | 11.25 | sdB | 29460±450 | 5.00±0.07 | −1.18±0.15 | 0.34±0.04 | 2.92±0.33 | |
| 410982255 | 11:51:56 | −71:06:05 | 11.5 | sdB+G | | | | 1.02±0.02 | 0.98±0.02 | δ Sct or hybrid sdBV |
| 296945692 | 11:54:25 | −71:12:05 | 12.01 | sdB+G | | | | 0.96±0.01 | 1.05±0.01 | Ecl. bin (P = 8.31d) |
| 305898260 | 11:55:01 | −63:56:11 | 11.97 | sdB | 17640±120 | 5.34±0.04 | −2.68±0.28 | 0.60±0.40 | 1.7±1.1 | |
| 273218137 | 11:56:11 | −48:40:03 | 12.84 | sdB/DA? | 31970±220 | 5.70±0.06 | −3.07±0.20 | 1.88±0.04 | 0.53±0.01 | A. Kawka et al. (2007) |
| 454961165 | 11:56:36 | −77:52:05 | 16.16 | CV | | | | 0.46±0.04 | 2.15±0.17 | |
| 180205000 | 11:57:03 | −15:16:10 | 15.9 | sdB | 34760±450 | 5.88±0.07 | −2.28±0.18 | 0.49±0.067 | 2.06±0.28 | |
| 403800675 | 11:57:27 | −28:03:49 | 16.16 | DO | 61130±5000 | 8.81±0.30 | $< -1.8$ | 1.52±0.05 | 0.66±0.02 | See note in Section 5.6 |
| 428670887 | 11:58:40 | −20:29:51 | 16.01 | DA | 14620±150 | 8.42±0.15 | $< -2$ | 14.55±0.05 | 0.07±0.01 | DA, F. M. Jiménez-Esteban et al. (2023) |
| 332841294 | 12:02:26 | −51:54:59 | 13.44 | sdB | 31340±280 | 5.95±0.05 | −3.23±0.20 | 1.49±0.03 | 0.67±0.01 | |
| 380445207 | 12:08:00 | −65:51:50 | 12.26 | sdB+G | | | | 0.91±0.01 | 1.10±0.01 | |
| 402107174 | 12:09:21 | −28:04:13 | 15.83 | sdB | 30340±280 | 6.04±0.11 | −3.26±0.21 | 0.66±0.05 | 1.51±0.12 | |
| 258379678 | 12:09:28 | −43:58:10 | 15.34 | sdB | 32710±670 | 6.06±0.07 | −2.74±0.18 | 0.65±0.04 | 1.54±0.09 | sdB+dM, Ecl., A. J. Drake et al. (2017) |
| 22217594 | 12:14:21 | −45:26:38 | 15.16 | sdB | 28560±480 | 5.36±0.07 | −2.74±0.20 | 0.69±0.03 | 1.44±0.07 | |
| 450420664 | 12:24:30 | −61:33:15 | 10.74 | sdB+F | | | | 1.90±0.33 | 0.53±0.09 | TT Cru. Algol-type EB |
| 443619867 | 12:24:32 | −26:35:16 | 14.63 | sdB+F | 32100±1860 | 5.77±0.18 | −1.35±0.10 | 0.79±0.03 | 1.26±0.04 | He I; weak K line, *G* band? |
| 103831994 | 12:58:41 | −35:22:47 | 12.21 | sdB | 21920±350 | 4.46±0.05 | −1.53±0.04 | 0.12±0.04 | 8.2±2.8 | $M_G < -3.5$; B3V, J. K. Ratzloff et al. (2020) |
| 408552372 | 13:00:32 | −21:23:57 | 13.5 | sdB | 25790±490 | 5.49±0.06 | −2.74±0.11 | 1.50±0.03 | 0.67±0.01 | |
| 308179612 | 13:10:40 | −15:24:22 | 13.64 | sdB | 27260±260 | 5.63±0.06 | −2.93±0.16 | 1.54±0.03 | 0.65±0.01 | |
| 6116091 | 13:21:15 | −21:27:17 | 14.68 | sdB | 40870±1030 | 5.39±0.10 | −2.63±0.22 | 0.73±0.04 | 1.36±0.07 | sdO+dM, A. Stroeer et al. (2007); K15 |
| 363877893 | 13:23:04 | −47:46:41 | 13.02 | sdB(+F?) | | | | 0.22±0.03 | 4.55±0.52 | He I; weak K line? |
| 340223812 | 13:24:02 | −71:03:21 | 14.0 | sdB | 28960±360 | 5.59±0.06 | −2.57±0.14 | 1.51±0.02 | 0.66±0.01 | |
| 289149727 | 13:27:40 | −59:10:17 | 15.63 | sdB | 34690±670 | 5.90±0.10 | −2.57±0.17 | 0.67±0.03 | 1.50±0.07 | |
| 318720437 | 13:38:36 | −63:45:46 | 12.42 | sdB+F | 19130±220 | 5.80±0.05 | $< -3.3$ | 0.63±0.01 | 1.58±0.03 | |
| 241401813 | 13:40:01 | −53:11:54 | 10.36 | sdB+G | 17720±180 | 5.57±0.04 | −5.88±0.45 | 1.33±0.02 | 0.75±0.01 | |
| 1046158353 | 13:40:02 | −53:12:09 | 17.07 | sdB | 36820±680 | 5.85±0.13 | $< -3.1$ | 0.54±0.11 | 1.84±0.38 | |
| 241771689 | 13:56:29 | −49:34:03 | 12.16 | sdB | 36270±310 | 5.98±0.05 | −4.08±0.41 | 2.68±0.05 | 0.37±0.01 | sdB+G8V, N12, K15 |

**Table 1** – *continued*

| TIC/Name | RA | Dec. | G | SpT | $T_{\rm eff}$ | $\log g$ | $\log(n_{\rm He}/n_{\rm H})$ | Parallax | Distance | Comments/References |
|---|---|---|---|---|---|---|---|---|---|---|
| | (hh:mm:ss) | (dd:mm:ss) | (mag) | | (K) | ($cm\ s^{-2}$) | | (mas) | (kpc) | |
| 1035773311 | 14:02:44 | −55:13:20 | 17.46 | sdB | 34150±1470 | 5.25±0.20 | −4.30±1.48 | 0.35±0.09 | 2.87±0.75 | |
| 242176768 | 14:02:51 | −47:05:05 | 13.78 | sdB | 24560±330 | 6.11±0.06 | −3.34±0.16 | 1.79±0.04 | 0.56±0.01 | |
| 242186776 | 14:03:33 | −43:06:39 | 12.64 | ∼B4 | 23560±670 | 4.20±0.07 | −0.99±0.06 | 0.24±0.04 | 4.16±0.74 | |
| 242275285 | 14:07:40 | −45:49:58 | 11.52 | sdB+F | | | | 1.28±0.03 | 0.78±0.02 | |
| 408147637 | 14:13:00 | −59:19:35 | 14.09 | sdB | 28500±540 | 5.55±0.06 | −3.57±0.53 | 1.32±0.03 | 0.76±0.02 | |
| 332556988 | 14:23:01 | −52:01:05 | 11.76 | sdB+G | 6610±100 | 3.08±0.03 | | 1.69±0.02 | 0.59±0.01 | F? |
| 391290143 | 14:31:35 | −63:04:00 | 11.62 | sdB+F | | | | 1.09±0.03 | 0.92±0.03 | |
| 1019266145 | 14:31:39 | −63:03:49 | 16.27 | sdB? | 34970±990 | 6.27±0.11 | −0.47±0.08 | 0.83±0.04 | 1.21±0.06 | See note in Section 6. Strong He I |
| 398597669 | 14:38:04 | −65:10:58 | 15.97 | CV | | | | 0.67±0.03 | 1.51±0.07 | |
| 250144006 | 14:47:41 | −49:58:03 | 16.28 | sdB | 41100±1230 | 5.69±0.12 | −3.50±0.09 | 0.53±0.06 | 1.89±0.20 | Ecl. bin. sdB+dM, R. Culpan et al. (2022) |
| 129778070 | 14:49:50 | −44:40:09 | 16.08 | DAwk | 77500±3820 | 6.54±0.13 | $<-5$ | 0.75±0.05 | 1.34±0.09 | $M_G \sim 5$, IR excess |
| 261694578 | 15:09:55 | −67:33:04 | 12.31 | sdB+G | | | | 0.73±0.01 | 1.36±0.02 | |
| 455460222 | 15:16:14 | −61:12:44 | 10.77 | sdB | 18700±180 | 5.15±0.03 | −2.59±0.22 | 1.95±0.11 | 0.51±0.03 | |
| 263352137 | 15:23:16 | −70:22:52 | 13.28 | ∼B2 | 29040±360 | 4.32±0.09 | −1.10±0.07 | 0.09±0.02 | 11.4±2.8 | See note in Section 5.7 |
| 144582845 | 15:29:25 | −52:25:19 | 15.4 | sdB | 36570±540 | 6.03±0.08 | −3.81±0.60 | 1.04±0.04 | 0.96±0.04 | |
| 145812196 | 15:29:28 | −52:24:54 | 13.09 | sdB+G | 14470±660 | 4.49±0.13 | −3.48±1.32 | 0.49±0.02 | 2.02±0.06 | |
| 446919722 | 15:30:24 | −67:48:35 | 12.96 | ∼B2 | | | | 0.15±0.03 | 6.8±1.2 | See note in Section 5.7 |
| 461920379 | 15:33:10 | −52:23:20 | 13.9 | CV | | | | 1.22±0.02 | 0.82±0.01 | |
| 295901890 | 15:49:25 | −38:43:42 | 10.57 | sdB+F | | | | 1.35±0.04 | 0.74±0.02 | |
| 341225454 | 15:56:31 | −65:13:34 | 12.43 | sdB+G | | | | 0.67±0.01 | 1.51±0.03 | |
| 384295509 | 16:21:57 | −83:50:56 | 13.99 | sdB? | 36230±620 | 4.84±0.05 | −1.39±0.09 | 0.21±0.03 | 4.77±0.58 | $M_G \sim -0.5$ |
| 221969261 | 16:38:19 | −57:17:03 | 11.06 | sdB+G | | | | 1.15±0.02 | 0.87±0.01 | |
| 310102142 | 16:42:26 | −76:33:58 | 15.89 | sdB | 40150±1400 | 5.20±0.14 | −2.09±0.12 | 0.19±0.04 | 5.3±1.1 | |
| 420702904 | 16:46:21 | −55:34:11 | 12.44 | sdB+F | | | | 0.10±0.02 | 1.00±0.02 | |
| 420831735 | 16:46:28 | −55:34:27 | 10.81 | sdB+G | | | | 1.36±0.02 | 0.73±0.01 | |
| 191221080 | 16:49:54 | −29:34:38 | 12.8 | CV | | | | 1.91±0.02 | 0.53±0.01 | |
| 399540269 | 17:07:41 | −15:22:42 | 15.43 | sdB | 34260±540 | 5.34±0.09 | −0.99±0.06 | 0.48±0.04 | 2.08±0.15 | He-rich? |
| 217365202 | 17:20:57 | −46:50:38 | 13.34 | sdB? | 42500±600 | 5.90±0.20 | ∼2 | 1.68±0.05 | 0.59±0.02 | See note in Section 5.8 |
| 360220395 | 17:29:17 | −59:40:05 | 13.86 | sdOpec? | | | | 0.18±0.04 | 5.6±1.2 | CSPN? See note in Section 5.9 |
| 388832080 | 17:33:55 | −52:28:54 | 12.58 | sdB | 34890±390 | 5.06±0.09 | −1.43±0.08 | | | |
| 323890455 | 17:36:44 | −51:57:47 | 13.22 | sdB+G | | | | 0.49±0.02 | 2.03±0.07 | Outbursts. S. K. Sahoo et al. (2023) |
| 294196248 | 17:39:05 | −69:25:05 | 12.93 | sdB(+F?) | 20850±490 | 5.43±0.09 | −2.02±0.14 | 0.29±0.02 | 3.40±0.27 | He I; weak K line? |
| 363706224 | 17:48:20 | −49:40:46 | 11.8 | B1 | | | | 0.10±0.04 | 9.8±4.1 | B1V. See note in Section 5.4 |
| 337190387 | 17:51:32 | −56:51:16 | 16.5 | CV | | | | 1.15±0.05 | 0.87±0.04 | |
| 409644971 | 17:53:40 | −50:07:42 | 12.89 | sdB+G | | | | 1.28±0.57 | 0.78±0.35 | sdB+F7V, N12. Refl. bin. |
| 295046932 | 17:57:31 | −68:32:39 | 15.46 | sdB(+F?) | 40020±550 | 5.84±0.06 | −4.73±0.19 | 0.48±0.04 | 2.08±0.16 | Weak K line? |

**Table 1** – *continued*

| TIC/Name | RA (hh:mm:ss) | Dec. (dd:mm:ss) | G (mag) | SpT | $T_{\rm eff}$ (K) | $\log g$ (cm s$^{-2}$) | $\log(n_{\rm He}/n_{\rm H})$ | Parallax (mas) | Distance (kpc) | Comments/References |
|---|---|---|---|---|---|---|---|---|---|---|
| 276796039 | 18:02:02 | −83:17:06 | 14.06 | sdB | 33490±370 | 5.74±0.07 | −2.77±0.25 | 0.99±0.03 | 1.01±0.04 | IR excess |
| 326559609 | 18:02:20 | −36:05:20 | 14.06 | sdB | 28050±420 | 5.26±0.05 | −1.49±0.05 | 1.15±0.04 | 0.87±0.03 | |
| 76760933 | 18:02:49 | −55:32:59 | 13.83 | He-sdB | 32290±480 | 4.45±0.06 | −0.69±0.04 | 0.56±0.03 | 1.79±0.10 | HW Vir system, S. K. Sahoo et al. (2020) |
| 411918964 | 18:04:02 | −65:21:34 | 13.82 | sdB | 31320±190 | 5.87±0.05 | −2.21±0.07 | 1.40±0.03 | 0.71±0.02 | |
| 86141703 | 18:06:52 | −43:33:32 | 13.45 | sdB | 36540±3900 | 5.85±0.26 | | 1.34±0.03 | 0.75±0.02 | |
| 1695999069 | 18:07:07 | −45:25:37 | 16.23 | sdB | 32930±680 | 5.93±0.10 | −2.50±0.26 | 0.43±0.05 | 2.32±0.26 | |
| 1701292115 | 18:12:09 | −39:20:41 | 9.2 | sdB | 15970±160 | 4.89±0.05 | −2.37±0.31 | 2.31±0.04 | 0.43±0.01 | $M_G \sim 1$ |
| 1695657786 | 18:12:58 | −45:39:08 | 17.14 | sdB | 41490±1641 | 6.00±0.30 | 3.43±0.56 | 0.12±0.10 | 8.0±6.1 | See note in Section 6 |
| 365604859 | 18:16:24 | −65:49:11 | 11.77 | sdB/∼B5? | 25580±500 | 4.45±0.07 | −1.87±0.09 | 0.13±0.03 | 7.6±1.7 | $M_G \sim -4$ |
| 365606909 | 18:17:44 | −64:12:44 | 13.1 | sdB | 25850±390 | 4.84±0.12 | −1.47±0.03 | 0.14±0.03 | 7.1±1.3 | $M_G \sim -2$, early B? |
| 456516418 | 18:48:01 | −49:52:52 | 13.66 | CV | | | | 1.45±0.02 | 0.69±0.01 | |
| 277479500 | 18:55:02 | −31:09:49 | 13.03 | CV | | | | 1.79±0.02 | 0.56±0.01 | |
| 387107334 | 18:55:24 | −63:05:05 | 14.75 | sdB | 30800±310 | 5.69±0.07 | −2.55±0.22 | 0.91±0.04 | 1.10±0.04 | |
| 6665844 | 18:57:39 | −51:05:01 | 13.81 | ∼B3 | 21460±620 | 4.71±0.15 | −1.75±0.07 | 0.13±0.03 | 7.9±1.7 | $M_G \sim -1.5$ |
| 379574382 | 18:58:46 | −58:15:02 | 13.12 | sdB | 22640±270 | 5.35±0.05 | −4.24±0.44 | 0.22±0.02 | 4.55±0.45 | |
| 143699381 | 19:01:03 | −42:29:35 | 14.11 | sdB | 31310±300 | 5.71±0.05 | −3.44±0.36 | 0.39±0.23 | 2.5±1.5 | |
| 158235404 | 19:09:42 | −53:44:14 | 11.63 | sdB(+F?) | 27360±380 | 5.69±0.12 | −4.88±1.19 | 1.07±0.03 | 0.93±0.02 | He I; weak K line? |
| 31959467 | 19:18:49 | −31:04:40 | 13.73 | sdB | 28260±300 | 5.60±0.07 | −3.00±0.26 | 1.46±0.04 | 0.68±0.02 | |
| 230975415 | 19:21:28 | −54:36:33 | 15.59 | sdB | 28610±880 | 5.53±0.13 | −2.49±0.55 | 0.28±0.04 | 3.59±0.54 | |
| 319602897 | 19:24:53 | −59:10:21 | 14.74 | sdB | 30850±400 | 5.85±0.05 | –3.25±0.70 | 0.88±0.03 | 1.13±0.04 | |
| 261241692 | 19:31:26 | −62:25:17 | 14.71 | sdB(+F?) | 30750±140 | 5.88±0.04 | −2.99±0.09 | 0.81±0.03 | 1.23±0.05 | Weak K line? |
| 466089931 | 19:34:01 | −60:13:10 | 15.62 | sdB | 30770±270 | 5.68±0.08 | −2.35±0.09 | 0.63±0.05 | 1.58±0.12 | |
| 320055780 | 19:34:09 | −55:16:49 | 15.89 | sdB | 31000±370 | 5.72±0.05 | −3.13±0.42 | 0.51±0.05 | 1.95±0.20 | |
| 265124418 | 19:35:37 | −76:48:14 | 15.26 | sdB | 28290±500 | 5.81±0.10 | −3.03±0.39 | 0.83±0.03 | 1.20±0.04 | |
| 320660807 | 19:48:55 | −58:37:38 | 14.43 | sdB | 29020±190 | 6.00±0.05 | −4.30±0.71 | 1.22±0.03 | 0.82±0.02 | |
| 300213669 | 19:51:16 | −39:59:42 | 14.31 | sdB | 29740±480 | 5.91±0.08 | −2.77±0.10 | 1.01±0.04 | 0.99±0.04 | |
| 80170223 | 19:54:14 | −42:07:05 | 13.88 | sdB | 30180±90 | 5.98±0.03 | −2.82±0.09 | 1.23±0.04 | 0.81±0.02 | |
| 352315023 | 20:01:52 | −71:57:26 | 12.93 | sdB | 28260±710 | 6.01±0.09 | −3.24±0.44 | 1.83±0.03 | 0.55±0.01 | |
| 1990074078 | 20:08:11 | −53:01:37 | 15.22 | sdB | 31750±390 | 5.95±0.07 | −3.51±1.26 | 0.76±0.04 | 1.32±0.07 | |
| 269766236 | 20:10:10 | −36:12:25 | 13.39 | sdB | 30040±130 | 5.87±0.04 | −3.02±0.17 | 1.57±0.04 | 0.63±0.01 | |
| 101817287 | 20:14:25 | −52:39:24 | 12.54 | sdB | 30190±170 | 6.03±0.08 | −2.74±0.11 | 2.34±0.14 | 0.43±0.03 | |
| 34516482 | 20:20:59 | −30:30:31 | 15.33 | sdB | 31350±430 | 5.94±0.11 | −2.73±0.28 | 0.66±0.05 | 1.52±0.10 | N12 |
| 466277784 | 20:22:51 | −65:25:20 | 13.28 | sdB | 30100±330 | 5.98±0.07 | −3.02±0.31 | 1.69±0.03 | 0.59±0.01 | K15 |

**Table 1** – *continued*

| TIC/Name | RA (hh:mm:ss) | Dec. (dd:mm:ss) | G (mag) | SpT | $T_{\rm eff}$ (K) | $\log g$ ($\rm cm\,s^{-2}$) | $\log(n_{\rm He}/n_{\rm H})$ | Parallax (mas) | Distance (kpc) | Comments/References |
|---|---|---|---|---|---|---|---|---|---|---|
| 471013511 | 20:57:15 | −38:11:51 | 14.24 | sdB | 30440±360 | 5.87±0.052 | −2.84±0.21 | 1.07±0.04 | 0.93±0.03 | K15 |
| 1988868455 | 20:57:35 | −61:55:25 | 16.22 | sdO | 55710±3060 | 5.62±0.20 | −2.01±0.08 | 0.45±0.06 | 2.21±0.28 | |
| 126659216 | 21:00:23 | −42:57:07 | 14.37 | sdB | 23610±530 | 5.03±0.07 | −2.87±0.25 | 0.94±0.04 | 1.07±0.05 | |
| 79052662 | 21:01:49 | −50:51:41 | 14.25 | sdB | 15700±220 | 4.90±0.08 | −3.07±0.33 | 0.21±0.02 | 4.72±0.45 | $M_G < 0.4$, bhb? |
| 29840077 | 21:06:08 | −25:39:37 | 15.42 | sdB | 28510±380 | 5.44±0.09 | −3.33±0.25 | 0.45±0.05 | 2.21±0.24 | |
| 231629787 | 21:08:43 | −56:37:05 | 14.37 | sdB+F | 26550±500 | 5.47±0.09 | $<-4.5$ | 0.79±0.02 | 1.26±0.03 | Ecl. bin. (P = 0.26d) |
| 159735013 | 21:16:02 | −38:29:56 | 10.95 | sdB | 28570±380 | 5.34±0.05 | −2.27±0.09 | 3.33±0.05 | 0.30±0.01 | |
| 159734503 | 21:16:02 | −37:14:16 | 13.91 | sdB | 30880±310 | 5.77±0.06 | −2.68±0.26 | 1.13±0.04 | 0.89±0.03 | |
| 410442849 | 21:18:49 | −64:25:13 | 14.72 | CV | | | | 1.58±0.02 | 0.64±0.01 | |
| 302114308 | 21:30:02 | −23:59:26 | 15.96 | sdB | 31980±550 | 5.75±0.16 | −2.29±0.13 | 0.61±0.06 | 1.64±0.15 | |
| 139723188 | 21:31:32 | −49:57:09 | 15.25 | sdOB | 37660±570 | 5.91±0.06 | −1.52±0.06 | 0.74±0.04 | 1.36±0.08 | sdOBV, D. Kilkenny et al. (2019) |
| 231695087 | 21:32:55 | −59:20:49 | 14.37 | sdB | 28590±300 | 5.66±0.04 | −3.62±0.34 | 0.70±0.06 | 1.43±0.12 | |
| 316788032 | 21:34:55 | −54:46:35 | 14.76 | sdB | 19310±440 | 4.72±0.13 | −2.09±0.22 | 0.15±0.03 | 6.9±1.4 | $M_G < 0$ |
| 352480413 | 21:36:01 | −72:48:27 | 12.34 | sdB | 25820±320 | 5.37±0.04 | −2.55±0.12 | 2.32±0.04 | 0.43±0.01 | sdBV binary, C. Koen (2009). K15, H17 |
| 270535918 | 21:38:51 | −31:00:43 | 13.41 | sdB | 14670±100 | 5.60±0.04 | | 0.74±0.02 | 1.36±0.04 | HW Vir system, S. K. Sahoo et al. (2020) |
| 209393544 | 21:41:56 | −29:16:30 | 12.8 | sdB | 29200±400 | 5.37±0.07 | −2.71±0.11 | 1.72±0.05 | 0.58±0.02 | See note in Section 5.10 |
| 147349694 | 21:44:54 | −42:50:48 | 13.88 | sdB | 30850±220 | 5.79±0.04 | −2.64±0.11 | 1.10±0.03 | 0.91±0.03 | |
| 278659026 | 21:53:41 | −70:04:32 | 11.58 | sdB | 28460±140 | 6.21±0.03 | −3.31±0.04 | 4.89±0.04 | 0.21±0.01 | K15, N12 |
| 53939726 | 21:54:22 | −23:59:59 | 14.72 | sdB | 30500±320 | 6.17±0.07 | −3.19±0.19 | 0.93±0.07 | 1.08±0.08 | |
| 229037897 | 22:00:01 | −33:12:49 | 15.69 | sdO(+F?) | | | | 0.33±0.06 | 3.01±0.58 | He II; no He I; weak K line? |
| 234287962 | 22:24:26 | −63:29:12 | 15.31 | sdB | 28880±460 | 5.18±0.10 | −3.32±0.57 | 0.05±0.03 | 22±14 | |
| 62483415 | 22:24:57 | −31:37:18 | 13.66 | sdOB | 41290±1110 | 6.30±0.12 | | 1.58±0.04 | 0.63±0.02 | sdOBV, D. Kilkenny et al. (2009), H17 |
| 421895532 | 22:38:22 | −76:52:43 | 13.99 | sdB+? | 33110±420 | 6.01±0.09 | −2.24±0.12 | 1.49±0.02 | 0.67±0.01 | |
| 89435287 | 22:38:54 | −23:52:21 | 11.72 | ∼B4? | 25550±470 | 4.24±0.06 | −1.33±0.10 | 0.24±0.04 | 4.25±0.72 | $M_G \sim -2.2$ |
| 44625421 | 22:45:16 | −47:53:08 | 15.49 | sdB | 29580±620 | 5.49±0.08 | −2.18±0.16 | 0.67±0.05 | 1.50±0.11 | |
| 469978554 | 22:48:30 | −68:11:41 | 14.46 | He-sdO | 45030±620 | 4.36±0.04 | 1.86±0.20 | 0.64±0.03 | 1.56±0.07 | |
| 469981019 | 22:49:53 | −68:06:27 | 12.6 | sdO | 38170±450 | 5.79±0.05 | −3.19±0.23 | 1.64±0.04 | 0.61±0.01 | |
| 237313549 | 22:55:06 | −62:02:31 | 13.76 | sdB | | | | 0.19±0.02 | 5.13±0.50 | H$\alpha$ emission. $M_G \sim -0.4$ |
| 220490049 | 22:56:24 | −59:10:14 | 14.25 | sdB/DAB? | 35150±670 | 5.53±0.11 | −1.98±0.23 | 1.62±0.02 | 0.62±0.01 | Merger, J. Vos et al. (2021) |
| 161402643 | 23:01:56 | −48:03:48 | 12.92 | sdB | 28400±240 | 5.46±0.08 | −2.69±0.13 | 1.88±0.04 | 0.53±0.01 | sdB+WD, R. Culpan et al. (2022) |
| 260795163 | 23:10:35 | −68:49:30 | 12.54 | sdB | 24090±310 | 5.17±0.05 | −2.67±0.11 | 2.02±0.04 | 0.49±0.01 | |
| 262818577 | 23:14:45 | −55:15:42 | 14.02 | sdB | 28420±330 | 5.54±0.07 | −3.20±0.27 | 1.08±0.03 | 0.92±0.03 | |
| 9035375 | 23:19:36 | −22:19:03 | 12.19 | sdB | 22950±360 | 5.15±0.06 | −2.25±0.05 | 0.36±0.04 | 2.75±0.29 | |
| 169285097 | 23:44:21 | −34:27:00 | 10.91 | sdB | 29800±220 | 5.49±0.03 | −2.84±0.10 | 4.17±0.06 | 0.24±0.01 | sdBV, H17 |
| 33984762 | 23:50:09 | −26:22:52 | 15.43 | CV | | | | 1.78±0.04 | 0.56±0.01 | |
| 234295068 | 23:51:01 | −64:28:54 | 13.29 | sdB | 25070±390 | 5.41±0.05 | −2.49±0.07 | 1.51±0.03 | 0.66±0.01 | |
| 355638102 | 23:53:20 | −57:16:48 | 15.7 | He-sdO | 38320±630 | 6.51±0.13 | −0.62±0.08 | 0.65±0.04 | 1.53±0.09 | |

**Table 2.** Additional comments from the variability analysis (S. K. Sahoo et al. 2020) for the anomalous stars discussed in the latter part of Section 4.1.

| TIC | Comments from *TESS* data |
| --- | --- |
| 337216760 | Peaks $< 7$ cycles $d^{-1}$ |
| 280098635 | Peak at 2.5 cycles $d^{-1}$ |
| 56124677 | Peak at 45, multiple peaks below 11 cycles $d^{-1}$ |
| 77372867 | Peak at 2.48 cycles $d^{-1}$ + harmonic |
| 202273662 | Eclipsing binary, P $\sim$ 5 d |
| 187657618 | Peak at 1.35 cycles $d^{-1}$ |
| 50106987 | Peaks $< 7$ cycles $d^{-1}$ |
| 113929655 | Rotational variable? peak at 0.7 cycles $d^{-1}$ + 2 harmonics |
| 196417751 | Rotational variable? peaks at 0.6 and 0.86 cycles $d^{-1}$ |
| 102207188 | Peaks at 1.76, 5.93, 7.68 and 26.3 cycles $d^{-1}$ |
| 163144312 | Rotational? f = 2c/d and harmonics but modulated frequencies, so no strict multiples |
| 103831994 | Probably rotational; peak at 0.85 cycles $d^{-1}$ + first harmonic |
| 242186776 | Possible very long period + peak at 3 cycles $d^{-1}$ |
| 76760933 | HW Vir system; crowded field; *TESS* data probably contaminated |
| 1701292115 | Blended object, eclipsing binary (P = 1.8) with a significant out-of-eclipse variation |
| 365604859 | Probably rotational; peak at 0.67 cycles $d^{-1}$ with modulated harmonics |

possibilities – and published results – in the ‘comments’ section of Table 1.

### 4.2 Atmospheric analysis

Although the spectrograms obtained for classification are rather low dispersion for atmospheric analysis – and, at the faint end of our sample, have too poor signal-to-noise ratio– where possible, we have attempted to determine $T_{\rm eff}$, $\log g$ and the relative helium abundance for our programme stars.

We used the data-driven steepest-descent fitting procedure implemented in XTGRID (P. Németh et al. 2012), which was specifically designed to automate the spectral analysis of early-type stars using TLUSTY/SYNSPEC (I. Hubeny & T. Lanz 2017) non-local thermodynamic equilibrium (non-LTE) stellar atmosphere models, to derive surface parameters. The method employs an iterative chi-square minimization approach to fit observed data. Commencing with an initial model, the process converges on the best fit through successive approximations along the chi-square gradient. To reduce systematic effects such as blaze function correction, flexure, or flux inconsistencies due to vignetting or slit-loss, the models were compared with observations via a piecewise normalization.

To determine the parameters of hot stars, both the completeness of included opacity sources and departures from LTE are crucial for accuracy. We determined that TLUSTY models, with H and He composition, yield reliable results within the constraints of spectral resolution, coverage, and signal-to-noise ratio of the survey data. XTGRID dynamically computes the required TLUSTY atmosphere models and synthetic spectra, incorporating a recovery method to tolerate convergence failures and expedite convergence on a solution with a minimum number of models.

Fig. 1 shows the best fits for a representative selection of spectra, and Fig. 2 shows the distribution of stars in the $T_{\rm eff} - \log g$ and $T_{\rm eff} - \log {\rm He/H}$ diagrams. The surface parameters are listed in Table 1. Most stars appear along the extreme horizontal branch (EHB) and between the He-rich and He-poor sequences. P. Németh et al. (2012) identified two sdB groups that show a correlation between atmospheric parameters and pulsation properties. These groups are visible near 28 000 and 33 000 K as overpopulations, although skewed by the low spectral resolution and peculiar instrumental profile of Grating 7 of SpUpNIC (see below).

Parameter errors were evaluated by mapping the chi-square statistics around the solution. The parameters were altered in one dimension until the 60 per cent confidence limit was reached. Correlations near the best-fitting values were incorporated into the final results for the surface temperature and gravity.

We experienced the issue with Grating 7 of SpUpNIC described by L. A. Crause et al. (2019). The instrumental broadening profile is skewed and non-Gaussian. In order to mitigate the effect of the peculiar instrumental profile we constructed an approximate line profile from the observations of calibration arc lines and applied this profile in our convolution for instrumental broadening.

We worked on single-lined and composite spectrum systems but did not attempt to analyse the CVs, for example. Our attempted spectral disentangling of the low-resolution, non-flux-calibrated composite spectra resulted in large systematic uncertainties, and we therefore do not report these results here.

### 4.3 Parallaxes

Accurate positions (RA, Dec.), parallaxes and G magnitudes were taken from *Gaia* Data Release 3 (DR3; see Gaia Collaboration 2016, 2023) and are listed in Table 1. To calculate distances we applied zero-point corrections to parallaxes as prescribed in L. Lindegren et al. (2021). We have only given the numbers for parallax (mas) and distance (kpc) to 2 decimal places. This is due to space constraints in the table but, for almost all our stars, more than 2 decimals is not warranted. There are a few exceptions and the reader should go to the original *Gaia* source material for more accurate data where parallaxes are a few mas or, conversely, where the distance errors are low ($\sim$0.01 kpc).

## 5 NOTES ON INDIVIDUAL STARS

In this section. we give some discussion on stars with discrepancies between assigned spectral types and other information or cases where the spectral type is unclear or unusual.

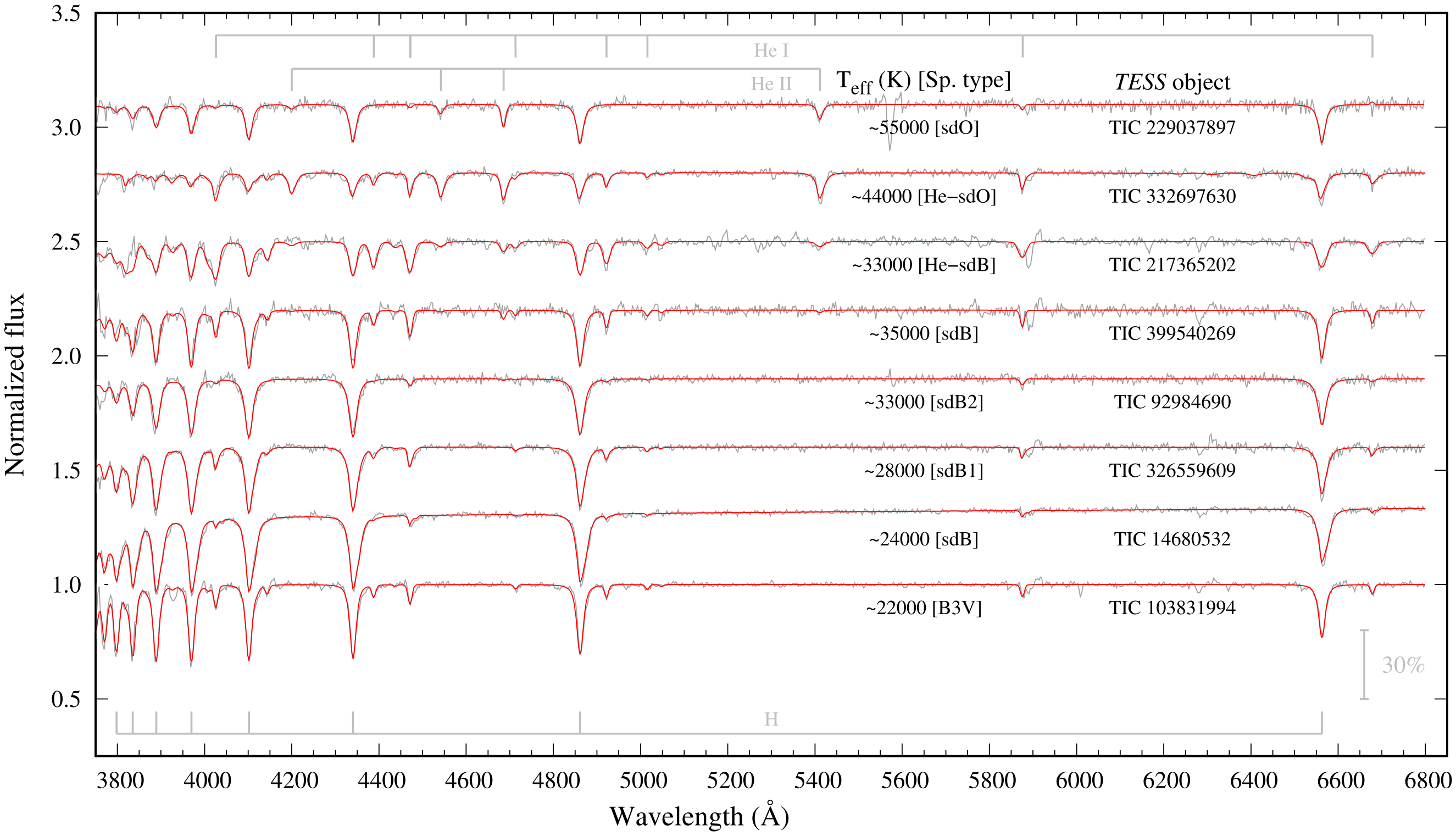

**Figure 1.** Best-fitting TLUSTY/XTGRID models for a selection of representative spectra for various spectral types in the sample.Q.8

## 5.1 TIC 672703009

TIC 672703009 has a rather peculiar spectrum. The only lines clearly discernible are H $\alpha$, H $\beta$, He II 4686 and 5412 Å, and much weaker H $\gamma$ and He II 4541 (see Fig. 3). The *Gaia* parallax gives $M_V \sim 8$; our log $g$ of 7.6 is consistent with a white dwarf star. Comparison with fig. 6 of F. Wesemael et al. (1993) indicates that this star is very hot – there is no sign of He I 4471 – in agreement with our rather uncertain $T_{\rm eff} = 73\,350 \pm 8450$. The spectrum is not dominated by He II 4686, suggesting the alternate lines of the He II Paschen series might be blended with Balmer series lines; hence our DOA? classification.

## 5.2 TIC 262759774, TIC 284029149, and TIC 284329074

The spectrum of TIC 262759774 shows Balmer series to H8, possibly H9. H $\alpha$ is completely in emission, H $\beta$ and H $\gamma$ show clear central emission in weak absorption features, and the remaining Balmer lines are weak. He I 4471 may be present. The object is probably a CV; the *TESS* data show only a low-amplitude variation at about 7.1 cycles $d^{-1}$ which might then be the orbital period. The parallax gives an absolute magnitude $M_V \sim 3.5$, but if the object is a CV, much of the light will come from the hot spot, which will also distort the spectral analysis.

The spectrum of TIC 284029149 shows Balmer series to n = 11, maybe 12. These appear to be somewhat filled; at the low dispersion, faint emission peaks are just discernible in H $\alpha$ to H $\epsilon$. Weak Ca II K is present. The object might be a CV; the *TESS* data show only a low-amplitude variation at about 10 cycles $d^{-1}$ which could then be the orbital period.

TIC 284329074 is similar to TIC 262759774. H $\alpha$ is in emission, H $\beta$ has strong central emission, and the remaining Balmer lines (to H8) are broad and weak. He I 4471 is present with central emission. Probable CV; only low-cadence *TESS* data are available.

## 5.3 TIC 453168096

In our spectrogram of TIC 453168096, we see Balmer series to n = 12, a strong K line and weak *G* band, hence our classification of sdB+G (see Fig. 4). However, the strong parallax ($5.7 \pm 0.7$ mas) indicates an absolute magnitude of +8.7, too faint for an sdB star and rather bright for a white dwarf, although a few of the hottest white dwarf stars are as bright as this (see fig. 7 of N. P. Gentile Fusillo et al. 2021). Our spectrogram is not consistent with a normal white dwarf star.

The referee suggested the possibility that the primary could be an extremely low-mass white dwarf (ELM), which would explain the low luminosity. Our best fit to the spectrogram and multiwavelength photometry (see Section 6 for details) is obtained using a composite model, resulting in approximate values of $T_{\rm eff}$, log $g$ of (18100 K, 5.8) for the primary and (6750 K, 5.0) for the secondary. The primary values (and the derived absolute magnitude) are consistent with an ELM, but the light from a mid-F companion would completely dominate the system. A single star would be too hot for Ca II lines to appear. Our low-dispersion results are thus inconclusive. (It is always possible that a compound spectrum could be produced by two unrelated stars in nearly the same line of sight.)

## 5.4 TIC 309437982, TIC 362098036, and TIC 363706224

TIC 309437982 was classified as sdB on the basis of Balmer series visible to about n = 12. Moderately broad lines of He I are clearly present (see Fig. 5). However, our spectral analysis gives $T_{\rm eff}$, log $g = (31500$ K, $4.4$ cm s$^{-2})$ indicative of a main-sequence, late O star. But the absence of He II 4686 rules out a spectral type earlier than about B0. The parallax is weak ($0.08 \pm 0.03$ mas) but does suggest a luminous star; if we accept it at face value, the absolute magnitude is about $-4$, equivalent to $\sim$B0.

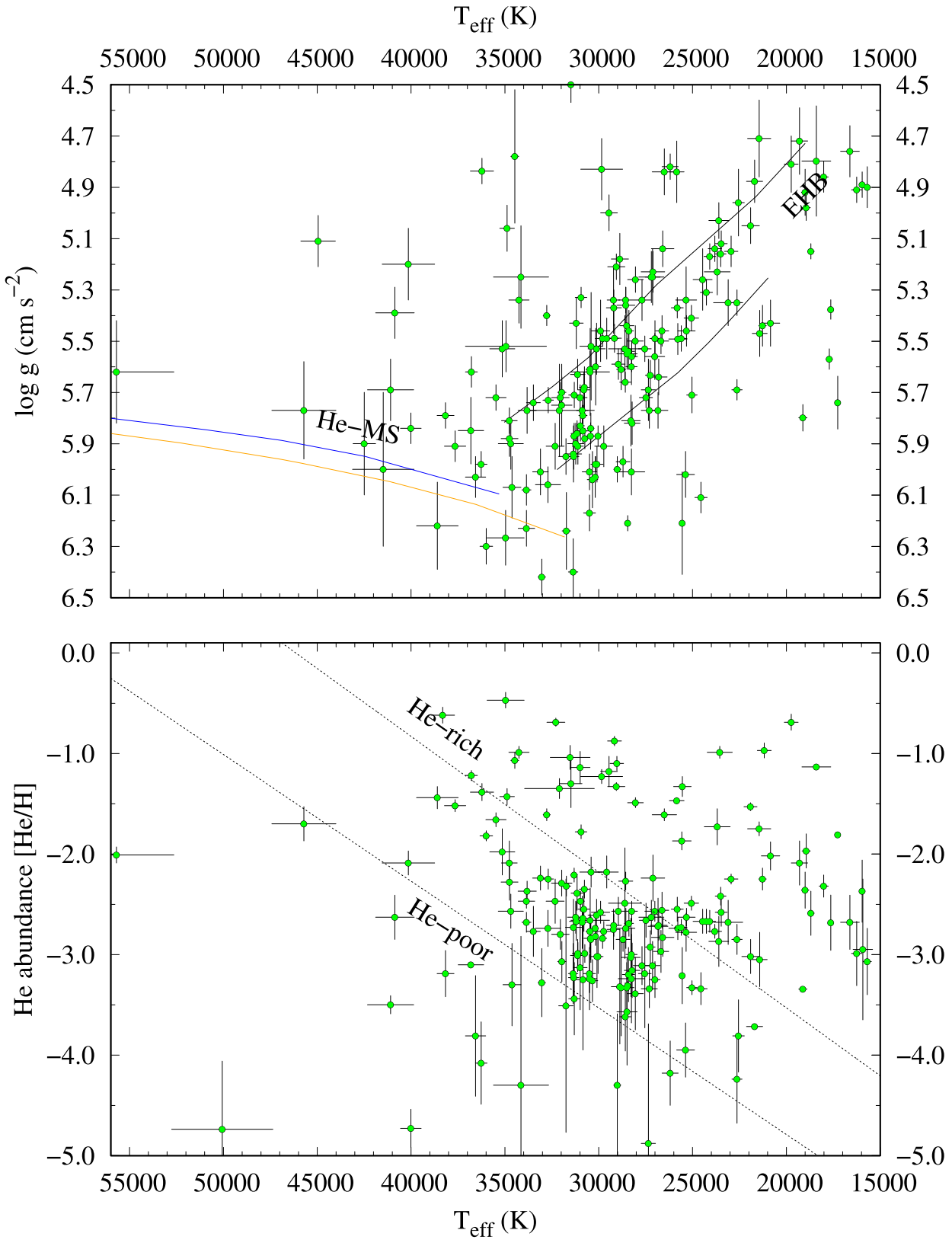

**Figure 2.** Distribution of stars from Table 1 in the $T_{\rm eff} - \log g$ and $T_{\rm eff} - \log {\rm He/H}$ parameter space. The strip of the EHB is taken from B. Dorman, R. T. Rood & R. W. O'Connell (1993; black lines). The helium main sequences are taken from B. Paczyński (1971; blue) and N. Divine (1965; orange). The boundary lines in the $T_{\rm eff} - \log {\rm He/H}$ panel, which separate He-rich and He-poor stars from the majority of sdB stars, were taken from P. Németh, A. Kawka & S. Vennes (2012), are based on independent studies, and coincide well with the distribution of the *TESS*-selected objects.

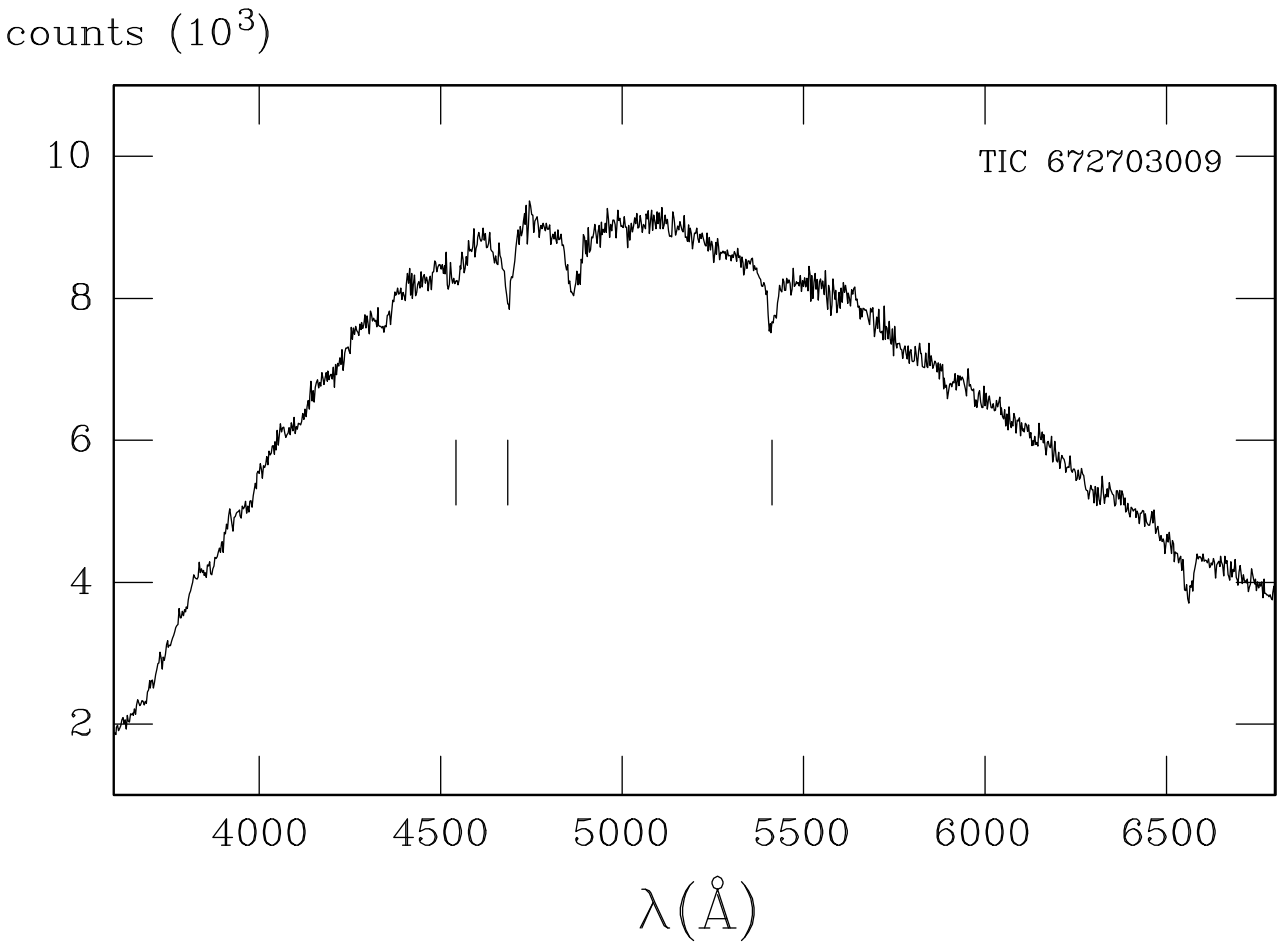

**Figure 3.** SAAO spectrogram of TIC 672703009. Short vertical bars indicate the lines of He II at 4686 Å and Pickering series at 5412 and 4541 Å. The lines near H $\alpha$ and H $\beta$ will be blended hydrogen + Pickering He II.

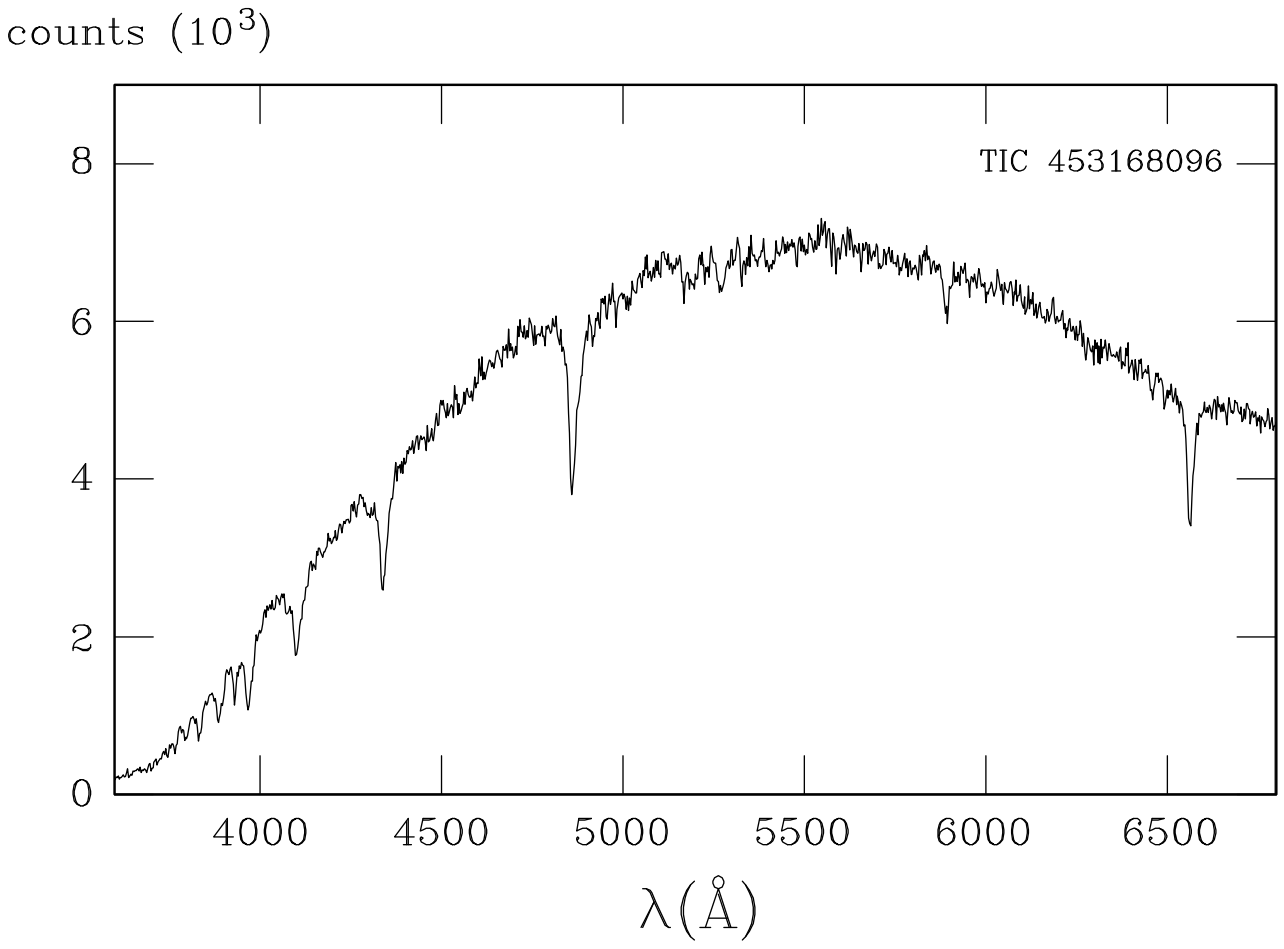

**Figure 4.** SAAO spectrogram of TIC 453168096. Balmer series lines of hydrogen are evident to about n = 12, as are Ca II 3933 Å and the blended Na D lines at 5886–5890 Å.

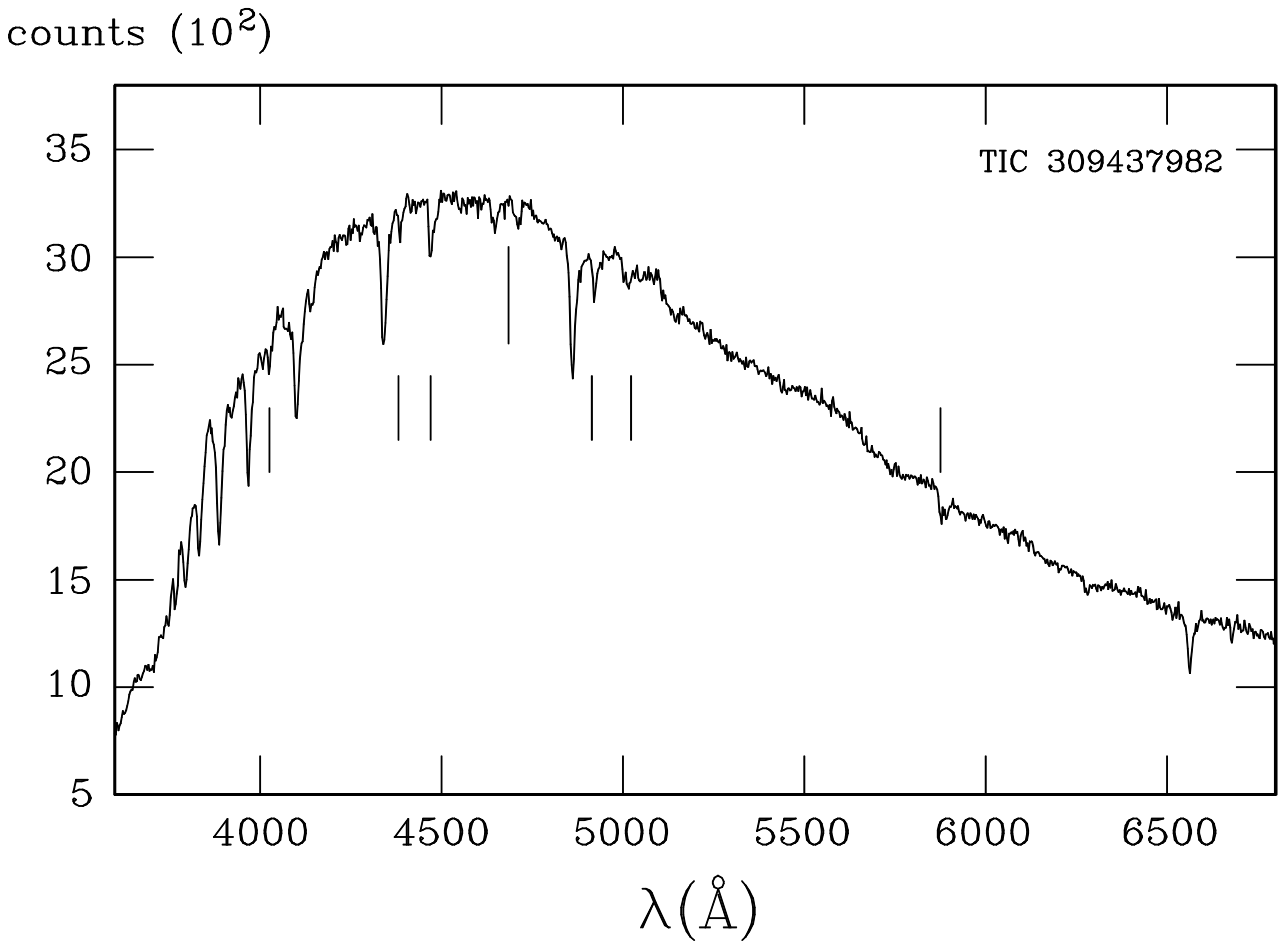

**Figure 5.** SAAO spectrogram of TIC 309437982. Short vertical bars indicate the lines of He I at 4026, 4387, 4471, 4921, 5015, and 5875 Å which all appear to be present. The longer vertical bar indicates He II 4686 Å which, if present, is very weak.

The spectrum of TIC 362098036 is very similar to that of TIC 309437982; Balmer lines are visible to about n = 12 and He I lines are clearly present and moderately broad. However, the atmospheric solution for this star indicates a low gravity and spectral type near B2. The parallax is more secure ($0.20 \pm 0.02$ mas) and gives an absolute magnitude of about $-2.2$, equivalent to B2 for a main-sequence star.

For both stars, the spectrum seems to be consistent with an sdB type but other evidence indicates a main-sequence early-B-type is more likely.

The spectrum of TIC 363706224 is also close to B1 but in this case we can easily see Balmer lines to n = 13 (maybe n = 14) and it is classified as B1V by J. K. Ratzloff et al. (2020).

### 5.5 TIC 449492139

Similar to the stars described in 5.3, the spectrum of TIC 449492139 shows Balmer lines only to n = 10 and weak He I lines. A broad, weak K line is also present. We have no atmospheric solution but the parallax ($0.14 \pm 0.03$ mas) indicates $M_G \sim -2.7$, equivalent to about B3 for the main sequence.

### 5.6 TIC 403800675

There seems to be some mild confusion in the literature regarding the identification of this star. It is a close visual double (separation $\sim$4 arcsec). From our spectroscopy, the northern star of the pair is clearly the hot white dwarf, GALEX J115727.6-280350; the southern is a late-type (K) star. TIC 403800675 is a known GW Vir star (M. Uzundag et al. 2022).

### 5.7 TIC 263352137 and TIC 446919722

Initially classified as sdB+F, TIC 263352137 was re-examined in the course of the process described in Section 4.1.2 and appears to be a luminous object. The Balmer series lines are visible to n = 13 or 14 and the lines are quite strong. A spectral type of B2 is assigned – moderately consistent with the derived $T_{\text{eff}}$, log $g$ ($\sim$29 000 K, $\sim$4.3) which indicate probably main sequence and possibly of even earlier type. The parallax ($0.087 \pm 0.021$ mas) is also consistent with a distant, main-sequence star ($\sim$B2; $M_V \sim -2.3$). At a Galactic latitude of b$\sim -11^\circ$, the Ca II K line is probably interstellar.

The spectrum of TIC 446919722 is closely similar to that of TIC 263352137 and was also classified as sdB+F initially. An assigned spectral type $\sim$B2 is moderately consistent with $M_V \sim -1.5$, determined from the *Gaia* parallax ($0.147 \pm 0.026$ mas) if the star is main sequence. Again, the K line is presumably interstellar (b$\sim -9^\circ$).

### 5.8 TIC 217365202

At first glance, this star appeared to be a white dwarf with Balmer series visible only to n = 8 or 9, but with strong He I lines (He I 4471 and 4026 are comparable in strength to nearby Balmer lines; see Fig 6). On closer inspection, the Balmer (and other) lines do not have the broad wings of white dwarf stars and He II 4686 is probably present as well as the blend near 4650 Å , indicative of a temperature hotter than a B2 main-sequence star. The spectrum is not close to any of the traditional subdwarf types (see fig. 1 of S. Moehler et al. 1990), though the parallax indicates an absolute magnitude $M_G \sim +4$, in the hot subdwarf range. The spectral analysis suggests ‘composite or contaminated?’ – an sdB + HesdB might produce the observed spectrum.

### 5.9 TIC 360220395

Another peculiar spectrum. Balmer series lines are visible to n = 10 and will be blended with Pickering series He II lines (as the alternate lines in that series are clear, along with He II 4686) but He I is not obvious. The star appears to be an O-type subdwarf; however, H $\alpha$ is in emission and there are two strong emission features peaking near 5000 Å. We have four spectrograms of this star, taken consecutively and co-added on 2020 Sep 27 and another four on 2022 Jul 15 – all show the same features, so they are unlikely to be artefacts.

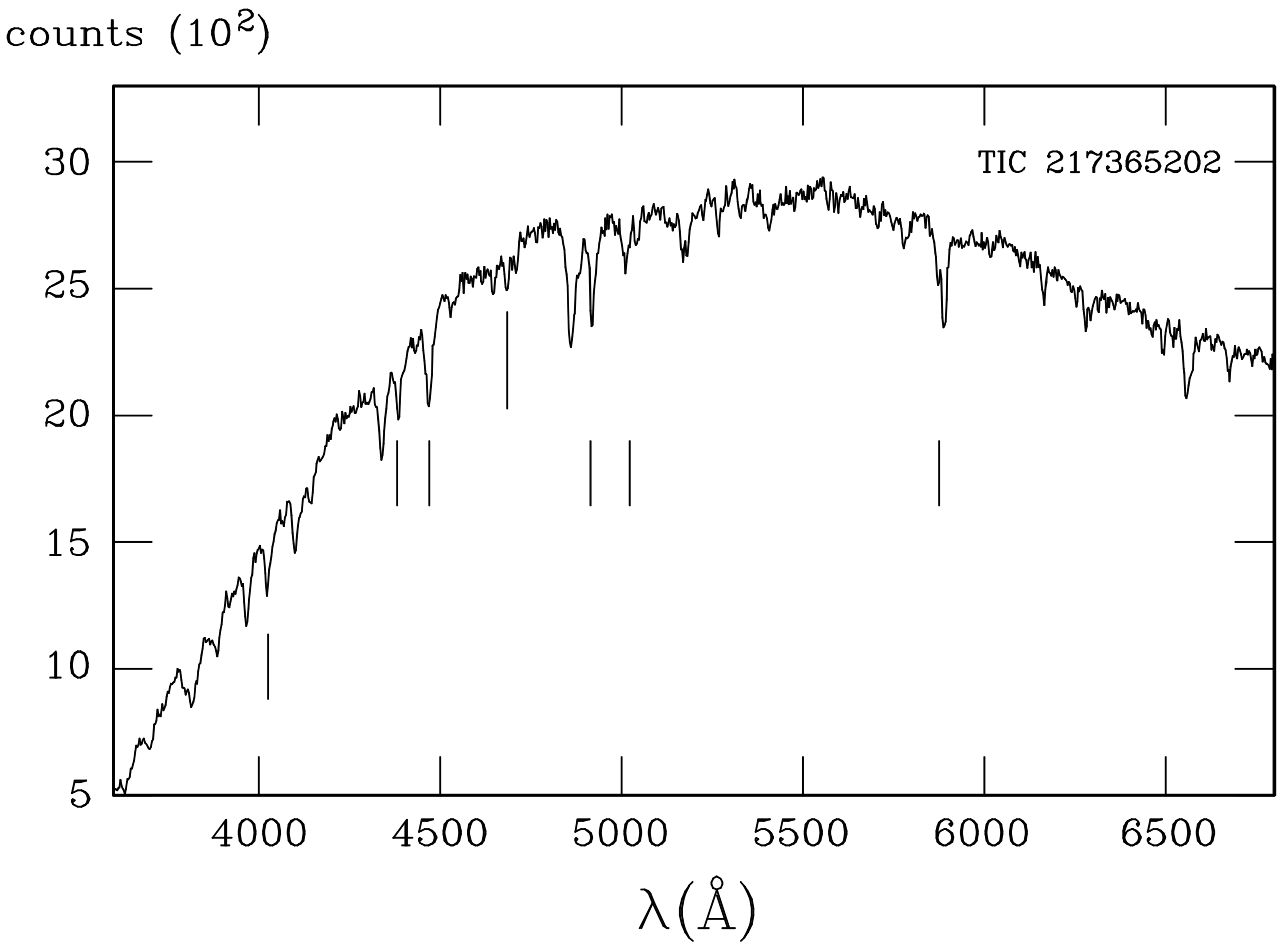

**Figure 6.** SAAO spectrogram of TIC 217365202. Short vertical bars indicate the lines of He I at 4026, 4387, 4471, 4921, 5015, and 5875 Å. The longer vertical bar indicates He II 4686 Å.

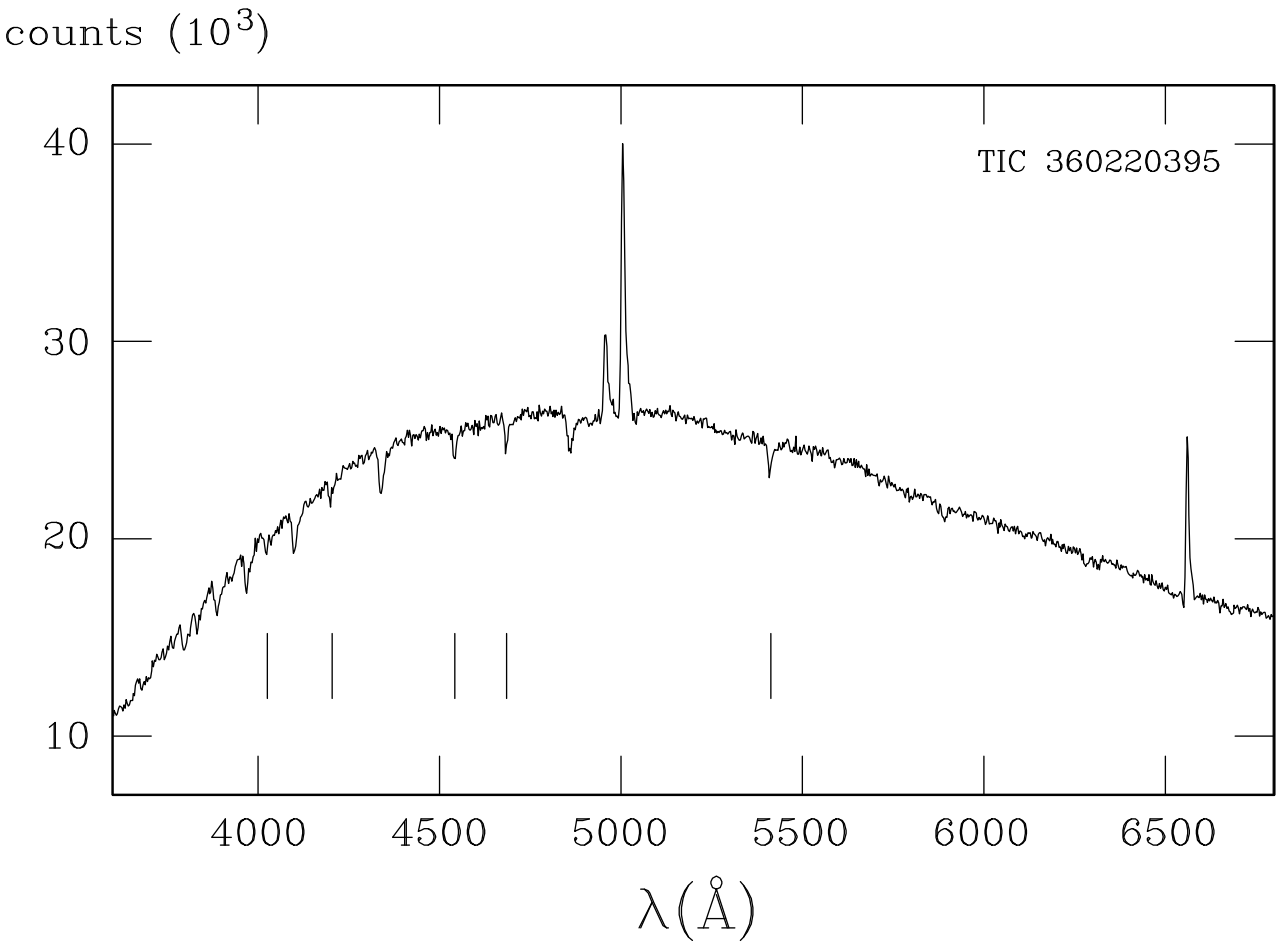

**Figure 7.** SAAO spectrogram of TIC 360220395. Short vertical bars indicate the lines of He II at 4686 Å and Pickering series at 5412, 4541, 4199, and 4025 Å. Alternate lines of the Pickering series are probably merged with the hydrogen Balmer series. Emission features near 5000 Å are probably the forbidden [O III] lines at 4959 and 5007 Å. The only obvious features between H $\alpha$ and $\sim$8500 Å are telluric absorption bands.

The merged spectrogram from 2022, shown in Fig. 7 is very similar to that of the central stars of some planetary nebulae, in which case the emission features would be the forbidden lines of [O III] common in planetary nebulae spectra [and originally labelled ‘nebulium’ by W. Huggins & W. A. Miller (1864), but shown to be [O III] by I. S. Bowen (1927)].

We have examined plates from the Digitised Sky Survey (DSS[2]) – UKSTU Red, Blue, and IR – but see no sign of nebulosity.

The pixels in the *TESS* cameras are quite large ($\sim$21 arcsec) and our target is about 19 arcsec from a somewhat brighter $\delta$ Scuti star, TIC 360220405 (= V1049 Ara). The *TESS* light curves for our target are thus heavily contaminated by light from the $\delta$ Scuti star, although when the two frequencies (and their harmonics) related to the latter are removed from the data, there appears to be no residual coherent signal. Nonetheless, during 2025 July 23–27 we obtained three short runs (∼2–3.5 h each) on TIC 360220395 using the SAAO 1-m telescope with a SHOC CCD photometer (R. Coppejans et al. 2013) and exposure times of 15 or 10s (cycle times, including read-out, of about 21 and 16 s, respectively). Data reduction and analysis were carried out using our standard practices (see e.g. D. Kilkenny, H. L. Worters & A. S. Baran 2024). In periodograms from individual runs, with typical (rms) noise levels around 0.5 millimag or less, we see no coherent signal greater than four times the noise and, in the best data, not greater than twice the noise. The highest few peaks in each data set do not recur in the other sets. In the combined data (rms ∼ 0.3 millimag), the highest peak is also less than four times the noise. We conclude that there is unlikely to be any rapid coherent variation in this star as great as 0.001 mag, between about 30s and an hour in period.

[2] https://stdatu.stsci.edu/cgi-bin/dss_form)

### 5.10 TIC 209393544

Our spectrogram shows broad Balmer lines, typical of an sdB star, and no other significant features. However, D. Kilkenny et al. (2016) classify the star sdB+F and the *TESS* data show a reflection effect with a period ∼ 0.45 d. The referee has noted that in an sdB+F binary with such a short period, the F star would overfill its Roche lobe, whereas an sdB+dM binary would show a reflection effect but spectral features from the secondary would not be visible. Therefore, it seems likely that the previously published spectral type is incorrect.

## 6 CONTAMINATED STARS

Along with the spectral analysis, XTGRID iteratively compares the calculated spectral energy distribution (SED) with broadband photometric data extracted from the VizieR Photometry Viewer[3] tool for each target. The SED fits provide internal consistency checks to determine whether the derived stellar parameters are consistent with the stellar class at the *Gaia* distance. They are also useful to identify hot stars in binaries with cool companions by their IR excess flux.

Particularly useful were data from the Two Micron All Sky Survey (M. F. Skrutskie et al. 2006) which has $J$, $H$, and $K_s$ passbands (∼1 3 μm); and from the *WISE* satellite (E. L. Wright et al. 2010) which has passbands (*W1–W4*) in the region ∼3 27 μm.

Some of our stars appear to have ‘contaminated’ spectrograms in that they have infrared (IR) excesses – in the absence of any clear cool star features in the visible. In some cases, this might be due to actual contamination from a very cool companion or an unrelated star close to the line of sight. In the far-IR (*W3*, *W4*), it can even be due to ‘local’ dust. We give some brief notes below on some of the more obvious cases as examples.

TIC 200323355 has no obvious cool star features in the visible but a definite IR excess at more than 10 μm. It appears isolated on DSS plates.

TIC 309658435 has a nearby star (unrelated?) of roughly equal brightness in the visible, which is probably the source of the IR excess. The spectral solution in Table 1 is for a single star.

TIC 1695657786 is confused; there are two nearby, brighter stars. A good spectral solution was not obtained with single or binary solutions. The best single-star solution is given in Table 1.

[3] https://vizier.cds.unistra.fr/vizier/sed/

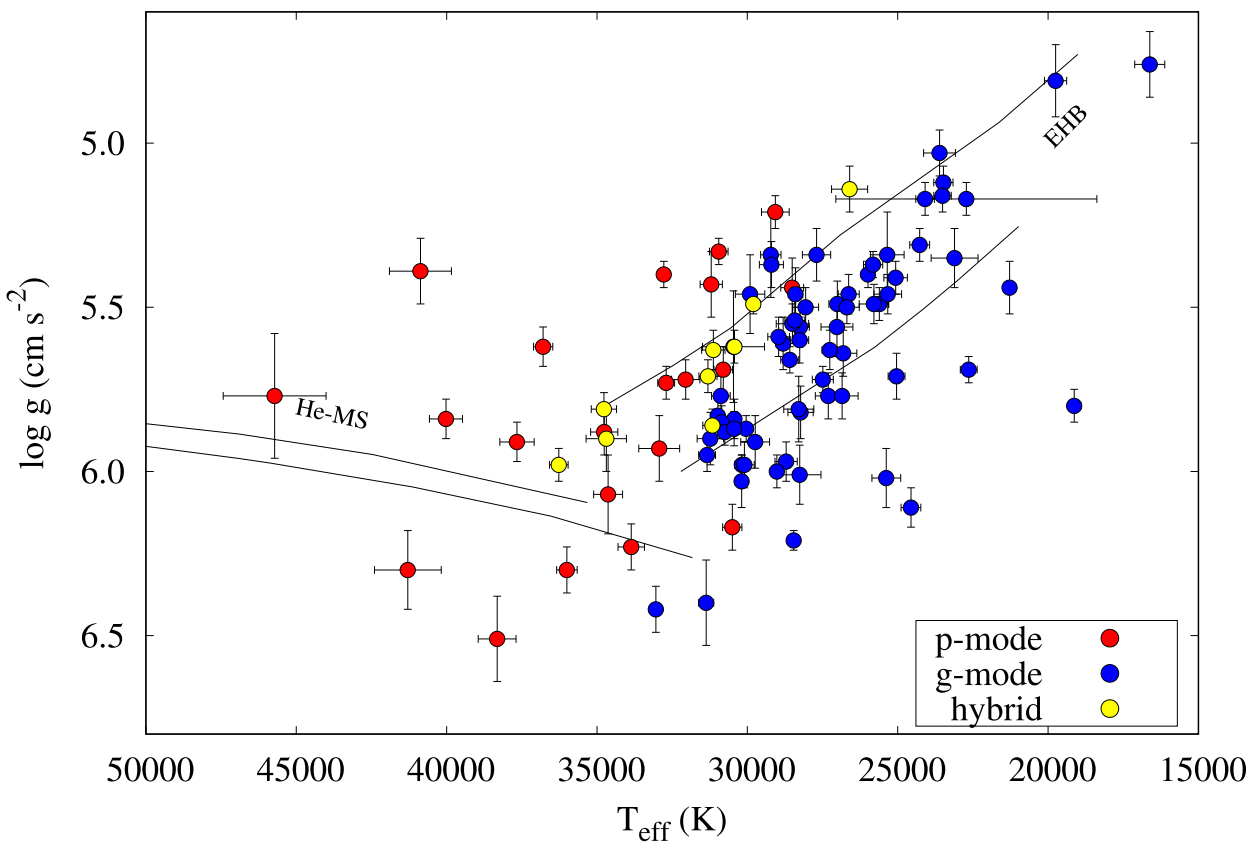

**Figure 8.** Distribution of confirmed pulsators in the $T_{eff}$–$\log g$ plane, corresponding to the upper panel of Fig. 2. Stellar parameters are derived from SAAO observations (Table 1), while pulsation types are adopted from S. K. Sahoo et al. (2020, 2023) and A. S. Baran et al. (2021). The EHB and helium main sequences are as defined in Fig. 2.

TIC 321175529 lies very close to the Galactic plane ($b = 0.16^\circ$) in a crowded field with at least one other star overlapping the image on DSS plates. The spectral analysis never completely converged.

TIC 1019266145 has no obvious companion. There is an excess in the near-IR ($J$ and $H$) but no *WISE* data. The spectral analysis indicates a helium-rich object (He-sdOB), but He II is not clearly visible in our spectrogram.

## 7 SUMMARY AND DISCUSSION

The principal aim of this work was to provide spectral types for stars shown to be small-amplitude, rapid variables by *TESS* data, and suspected to be hot subdwarf pulsators. The latter proved to be the case for most of our sample of 305 stars, with 164 objects classified as sdB, 77 as (probable or possible) sdB plus a late-type companion, and 16 classified as other types of hot subdwarfs. Twenty-one stars are probably cataclysmic variables and 13 appear to be normal B stars. (Note that exact numbers are not really justified; a few stars – discussed in Section 5 – are rather peculiar and a number of stars have contentious classifications, which we have indicated in the final column of Table 1). Hopefully, these new spectral types will aid future programmes for *TESS* – and other missions – by providing solid selection criteria. (Selection by colour clearly includes many types of objects and even the photometric variability is not an unique indicator, e.g. $g$-mode sdBV stars and $p$-mode $\delta$ Scuti stars are difficult to separate based on frequency patterns alone.)

We did not initially plan to carry out spectroscopic analyses but, although these were hampered by the low dispersion of our spectrograms, by using tailor-made methods and special calibrations for the instrumental broadening profile of the spectrograph, we were able to derive stellar surface parameters for many of our sample which are close to values from similar large surveys. However, individual objects can show large errors and to some extent the fine details in the distribution of stars in parameter space are lost. Despite this, our analyses provide the first published estimates of atmospheric parameters for many of our targets. As an example, Fig. 8 shows the distribution of known pulsators, for which we have determined $T_{eff}$, $\log g$ values in Table 1. The

*p*- and *g*-mode pulsators occupy distinct regions of the diagram, with the hybrid pulsators lying predominantly between the two groups, as seen in comparable figures such as fig. 1 of G. Fontaine et al. (2008).

Some 77 stars in Table 1 are listed as sdB+F or sdB+G (sometimes qualified with ‘?’), based on the appearance of late-type features – the K line or *G* band. This is about half the number classified simply as sdB. However, the implied binarity fraction of approximately one third in sdB stars is clearly a lower limit. Low-dispersion spectroscopy in the visible region will not detect white dwarf companions or main-sequence companions of K- and M-type. The ‘comments’ column of Table 1 indicates nine such systems (discovered elsewhere) which we have classified as sdB. A further six stars have light curves reported in the literature as eclipsing or of HW Vir type and our own atmospheric analyses (including published multiwavelength photometry; see Section 6) indicate infrared excesses in two other sdB stars.

The cataclysmic variables are in our sample simply because they satisfied the colour/magnitude limits noted in Section 2. Although their *TESS* light curves indicated binarity and/or chaotic higher frequency signals – typical of CVs – a check on the spectral type seemed useful.

About 16 stars in Table 1 (depending on criteria) are apparently normal B stars. As noted in Sections 5.4 and 5.7, we experienced difficulties in classifying some of these stars, as the Balmer series lines were only visible to about $n = 12$, suggesting high gravity. Taken as a group, their parallaxes are all small and the derived absolute magnitudes are typical of main-sequence stars (see Table 1). Additionally, their surface gravities – where we have been able to derive them – fall in the range $4.2 \leq \log g \leq 4.8$ and they are all relatively bright, with $G < 14$. The $\beta$ CMa stars fall in a fairly tightly defined group of pulsators, with spectral types $\sim$B2-3 IV-V, periods $\sim$1–7 h and amplitudes $\sim$0.01–0.3 mag. Thus, at least some of these stars are probably $\beta$ CMa stars. For example, the *TESS* photometry for TIC 50106987 shows several weak variations longer than $\sim$3.5 h [although we assign a tentative type $\sim$B5, the derived temperature (Table 1) suggests a type near B2]. Similarly, TIC 363706224 exhibits a photometric variation near 5.5 h plus harmonics. On the other hand, TIC 385924208 with a tentative type near B9 and variation near 15 h (probably indicative of binarity) has other variations in the range 0.4–0.7 h and would appear to be neither a $\beta$ CMa star, nor an sdB pulsator. These stars merit further investigation.

## ACKNOWLEDGEMENTS

This paper uses observations made at the South African Astronomical Observatory (SAAO) and has made extensive use of the SIMBAD data base and the VizieR catalogue access tool, operated at the Centre de Données astronomiques de Strasbourg (CDS) in Strasbourg, France.

PN acknowledges support from the Grant Agency of the Czech Republic (GAČR 22-34467S). This research has used the services of www.Astroserver.org under reference O2FOP0 and MQEOIW.

This paper includes data collected by the *TESS* mission. Funding for the *TESS* mission is provided by the NASA Explorer Program. This research has made use of the NASA Exoplanet Archive, which is operated by the California Institute of Technology, under contract with the National Aeronautics and Space Administration under the Exoplanet Exploration Program.

This work has made use of data from the European Space Agency (ESA) mission *Gaia* (https://www.cosmos.esa.int/gaia), processed by the *Gaia* Data Processing and Analysis Consortium (DPAC, https://www.cosmos.esa.int/web/gaia/dpac/consortium). Funding for the DPAC was provided by national institutions, in particular the institutions participating in the *Gaia* Multilateral Agreement.

This publication makes use of data products from the Wide-field Infrared Survey Explorer, which is a joint project of the University of California, Los Angeles, and the Jet Propulsion Laboratory/California Institute of Technology, and *NEOWISE*, which is a project of the Jet Propulsion Laboratory/California Institute of Technology. *WISE* and *NEOWISE* are funded by the National Aeronautics and Space Administration.

This publication makes use of data products from the Two Micron All Sky Survey, which is a joint project of the University of Massachusetts and the Infrared Processing and Analysis Center/California Institute of Technology, funded by the National Aeronautics and Space Administration and the National Science Foundation.

The Digitized Sky Surveys were produced at the Space Telescope Science Institute under U.S. Government grant NAG W-2166. The images of these surveys are based on photographic data obtained using the Oschin Schmidt Telescope on Palomar Mountain and the UK Schmidt Telescope.

## DATA AVAILABILITY

The data underlying this article will be shared upon reasonable request to the corresponding author.

This paper has been typeset from a TEX/LATEX file prepared by the author.